\documentclass{article}
\usepackage{iclr2027_conference,times}
\usepackage{amsmath,amsfonts,bm}

\def\eqref#1{equation~\ref{#1}}
\def\1{\bm{1}}

\DeclareMathAlphabet{\mathsfit}{\encodingdefault}{\sfdefault}{m}{sl}
\SetMathAlphabet{\mathsfit}{bold}{\encodingdefault}{\sfdefault}{bx}{n}

\usepackage{graphicx}
\usepackage{wrapfig}
\usepackage{booktabs}
\usepackage{xcolor}
\usepackage{pdfpages}
\usepackage{url}
\usepackage{adjustbox}
\usepackage{placeins}
\usepackage[hidelinks]{hyperref}

\iclrfinalcopy % disables line numbers and shows real authors

\title{Stimulus-conditioned flow matching captures shared variability in population spike trains}

\newcommand{\authsep}{\hspace{0.6em}}

\author{%
  \parbox[t]{\dimexpr\textwidth-2\tabcolsep\relax}{%
    \centering % change to \raggedright if you want ICLR's left-aligned look
    \normalfont\bfseries\normalsize
    Federico~D'Agostino\textsuperscript{1,2,4,5*}\authsep
    Jai~Bhagat\textsuperscript{3,4,5}\authsep
    Jaivardhan~Kapoor\textsuperscript{1,7}\authsep
    Alex~Gilbert\textsuperscript{3,4,5*}\authsep
    Zhuokun~Ding\textsuperscript{3,4,5*}\authsep
    Anaya~G.~Pouget\textsuperscript{3,4,5*}\authsep
    Surya~Ganguli\textsuperscript{3}\authsep
    Edgar~Y.~Walker\textsuperscript{3,4,5\textdaggerdbl}\authsep
    Fabian~H.~Sinz\textsuperscript{6}\authsep
    Katrin~Franke\textsuperscript{1,3,5}\authsep
    Sophia~Sanborn\textsuperscript{3,4,5\textdaggerdbl}\authsep
    Matthias~Bethge\textsuperscript{1,2\textdaggerdbl}\authsep
    Andreas~S.~Tolias\textsuperscript{3,4,5\textdaggerdbl}\authsep
    Konstantin~F.~Willeke\textsuperscript{3,4,5\textdaggerdbl}
    \\[1.2ex]
    \normalfont\small
    \textsuperscript{1}University of T\"ubingen \quad
    \textsuperscript{2}T\"ubingen AI Center \quad
    \textsuperscript{3}Stanford University \quad
    \textsuperscript{4}Metamorphic \\
    \textsuperscript{5}Enigma Project \quad
    \textsuperscript{6}CIDAS, University of G\"ottingen \quad
    \textsuperscript{7}ELLIS Institute T\"ubingen
    \\[0.8ex]
    \normalfont\small
    \textsuperscript{*}Co-first authors \quad
    \textsuperscript{\textdaggerdbl}Co-senior authors
    \\[0.8ex]
  }%
}

\begin{document}
\maketitle
% Strip all ICLR header text and the top rule (keeps page numbers in footer)
\fancyhead{}
\renewcommand{\headrulewidth}{0pt}
\begin{abstract}
In biological neural populations, repeated presentations of the same stimulus evoke distinct spike trains with structured, shared variability. Yet neural encoding models typically predict only the stimulus-conditioned mean response, either ignoring trial-to-trial variability or constraining it to a fixed parametric form. We introduce SpikeDiT, a stimulus-conditioned generative framework that models the joint distribution of population activity across neurons and time at 1 ms resolution. SpikeDiT pairs a modular stimulus encoder and a frozen single-neuron spike tokenizer with a latent flow-matching transformer, learning both stimulus-driven responses and shared fluctuations directly from individual trials without repeat labels. Across macaque visual cortex and ferret auditory cortex, SpikeDiT predicts mean responses competitively while recovering population noise-correlation patterns more accurately than latent-variable baselines. Ablating joint generation into independent per-neuron flows preserves mean accuracy but abolishes these shared fluctuations. Furthermore, jointly generated trials capture the relative timing of spikes across neurons and enable training-free completion, where observing part of the population improves same-trial predictions for unobserved neurons. By modeling the full joint distribution of millisecond-resolution spike trains, SpikeDiT provides a unified foundation for realistic in silico neural population modeling.

%Across these settings, the model matches or improves state-of-the-art conditional-mean prediction while substantially improving the reproduction of temporal spike statistics and shared trial-to-trial variability.
%\drafttodo{This sounds like a rather unsurprising conclusion (e.g. modeling the covariance of a Gaussian does not affect the location parameter estimate): These results show that accurate prediction of stimulus-driven responses and realistic modeling of shared neural variability need not be competing objectives.} 
\end{abstract}

\begin{figure}[h!]
\centering
\vspace{-0.3cm}
\includegraphics[width=1.0\linewidth]{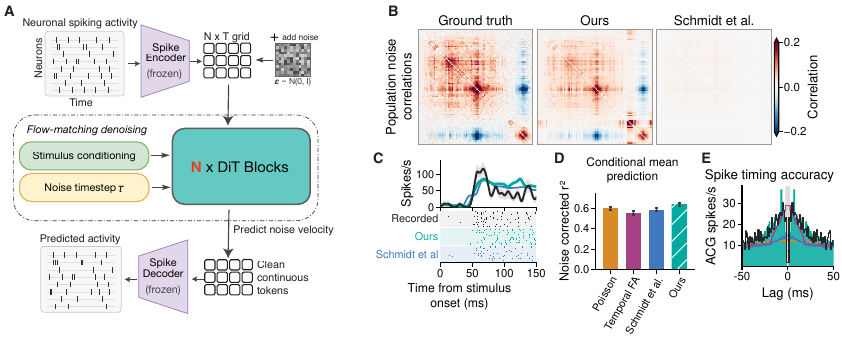}
\vspace{-0.4cm}
\caption{We present SpikeDiT (A), a latent flow transformer that generates population spiking activity (C) using neural data tokenizers. Our model reproduces the pattern and magnitude of population noise correlations (B), is competitive in predicting mean stimulus response (D), and generates individual and population spike times at millisecond resolution (C) with accurate spike-timing statistics (E). Error bars in (D): $\pm1$ s.e.m.\ across sessions.}
\label{fig:overview}
\vspace{-0.3cm}
\end{figure}

\section{Introduction}
\label{sec:intro}

When an animal sees the same image repeatedly, a neuron in visual cortex may fire more spikes on one presentation than on another. If another neuron tends to do the same across repeats, their spike counts are correlated even after accounting for the stimulus. Such \emph{noise correlations} are one way in which the response of a population differs from a collection of individual firing rates~\citep{cohen2011measuring}. Even in early sensory cortex, the stimulus-driven mean accounts for only a fraction of the variance on a single trial~\citep{arieli1996dynamics,stringer2019spontaneous}. The remaining variation can depend on brain state~\citep{ecker2014state}, can exceed that expected from a Poisson process~\citep{goris2014partitioning}, and has been linked to uncertainty in perception~\citep{Hoyer2003-ab,berkes2011spontaneous,orban2016neural}.

This distinction matters when an encoding model serves as an \textit{in silico} stand-in for a sensory experiment~\citep{yamins2014performance,klindt2017neural,sinz2018stimulus,cadena2019deep,lurz2021generalization,cowley2026compact,wingert2026auditory}. For example, two populations with the same tuning curves can carry different amounts of information about a stimulus, depending on which neurons fluctuate together~\citep{averbeck2006neural,cohen2011measuring}. A model that draws independent Poisson counts around each neuron's predicted rate cannot reproduce that difference. Latent-variable models can generate correlated responses by letting a shared state modulate the firing rates~\citep{yu2009gaussian,macke2011empirical,keeley2020identifying,bashiri2021flow,schmidt2025dynamic}, parametrically fixing the form of variability in advance. Here we ask how well an encoding model can recover those correlations if it can flexibly learn to generate the population's spike trains jointly.

Our model, SpikeDiT, treats each presentation as one draw from the distribution of spike trains given the stimulus (Figure~\ref{fig:overview}). To represent millisecond spike trains compactly, we use a single-neuron tokenizer introduced and benchmarked by \citet{ntt2026}. Here we learn a joint distribution of spike trains across neurons and time by training a stimulus-conditioned flow transformer on a fixed representation of neuronal tokenizers. By either drawing a single sample from our model or averaging across samples, our model is able to predict population activity, the expected response averaged across repeated draws, and noise correlations.

We evaluated mean responses and shared variability in macaque visual cortex during image viewing and in ferret auditory cortex during natural sound presentation. SpikeDiT remained competitive on mean prediction and recovered the pattern of shared fluctuations more accurately than any latent-variable baseline on both datasets. In the visual recordings, a flow trained to generate each neuron independently retained much of the mean accuracy. We then asked how much of the shared timing survived after removing each neuron's stimulus-driven response, and whether the activity of some neurons on a particular trial could help predict the others.

Images and sounds require different stimulus encoders. In both settings the flow learns from individual population responses without repeat labels or a target noise-correlation matrix. In auditory cortex it recovers the correlations across repeated sounds without a trial-onset cue. Simulated recordings from these fitted models could help researchers ask, for example, how much a small group of neurons reveals about a stimulus when its members fluctuate together as they do in the recording.

\section{Related work}
\label{sec:related}

\paragraph{Latent generative models.} Diffusion and flow models generate images, video and audio in the latent space of a pretrained autoencoder~\citep{rombach2022ldm,labsFLUX1KontextFlow2025a,Wan2025,evans2024stableaudio}. Transformer backbones can model grids of latent patches and condition their generation on another modality~\citep{peebles2023dit,yang2025cogvideox,esser2024sd3}. SpikeDiT applies this approach to a grid of neuron-time tokens conditioned on a sensory stimulus.

\paragraph{Encoding models and shared variability.} Deep encoding models use a shared stimulus feature extractor and neuron-specific readouts, usually with independent Poisson outputs~\citep{McIntosh2016-tr,Batty2017-ou,Antolik2016-va,cadena2019deep,sinz2018stimulus,lurz2021generalization,cowley2026compact,wingert2026auditory,Wang2025-zr,Willeke2025-pl}. A shared latent state can account for correlated responses on individual trials~\citep{yu2009gaussian,macke2011empirical}. Signal-and-noise factor models separate shared from stimulus-driven variability using repeats~\citep{keeley2020identifying}. FlowFA combines a shared state with an image-computable mean~\citep{bashiri2021flow}, while the Schmidt model introduces a state drawn independently in each time bin~\citep{schmidt2025dynamic}. We compare both approaches in Section~\ref{sec:results}.

\paragraph{Generative models of spike trains.} Point-process models capture neural dependencies with spike-history or shared-noise terms~\citep{pillow2008spatiotemporal,vidne2012modeling}. Other approaches learn to generate population activity through adversarial training~\citep{molano2018spikegan,ramesh2019adversarial}, or generative objectives~\citep{kapoor2024ldns,wei2026countfm}. Being our closest precedent, LDNS fits a population autoencoder per session. Its behavior-conditioned diffusion model generates latent trajectories that decode to Poisson rates, with optional spike-history filters for fine timing~\citep{kapoor2024ldns} (\hyperlink{ldns-observation}{Appendix~\ref*{app:model_comparison}}). SpikeDiT uses an image- or sound-conditioned flow over single-neuron tokens shared across sessions and decodes them directly to spikes on a 1\,ms grid. Appendix~\ref{app:ldns_style} compares the models on four sessions by fitting a stimulus-conditioned flow to the original LDNS autoencoder's latents.
\section{Methods}
\label{sec:methods}

We aim to learn the joint distribution of stimulus evoked population spike trains, binned at 1-ms resolution. For stimulus $x$ and recording session $s$, we represent the response as $\mathbf{Y} \in \{0,1\}^{N_s\times T}$, where $N_s$ is the number of recorded neurons and $T$ the number of 1-ms bins. SpikeDiT models $p(\mathbf{Y}\mid x,s)$ with a flow over tokens $Z_i\in\mathbb{R}^{T_z\times D}$ for each neuron $i$, where $T_z$ is the number of token windows and $D$ the token dimension (Figure~\ref{fig:fig_method}).

\subsection{Neural response tokenizer}
\label{sec:tokenizer}
\label{sec:representation}
We use the single-neuron convolutional variational autoencoder of \citet{ntt2026} as our frozen tokenizer, which is trained on spike-train encoding and reconstruction, not including any of the neuronal data used in this work.
The tokenizer encoder maps each nonoverlapping 100\,ms window of a neuron's spike train to a continuous token of size $D=16$. Applying the encoder separately across neurons and windows yields the population token grid
$\mathbf{Z} \in\mathbb{R}^{N_s\times T_z\times D}$. %,where $T_z=T/100$.
%Changed by Jai K. to match the implementation itself.
% The tokenizer decoder maps each token to per-millisecond spike probabilities, defining a Bernoulli model with conditionally independent spikes given the tokens, $p_{\mathrm{dec}}(\mathbf{Y}\mid\mathbf{Z})$ .
During tokenizer training, a KL penalty regularizes the variational posterior and SIGReg encourages an isotropic Gaussian latent space~\citep{balestriero2025lejepa}. 

The tokenizer decoder maps each neuron’s token sequence to per-millisecond spike probabilities, which define an independent Bernoulli reconstruction likelihood during tokenizer pretraining (Appendix~\ref{app:tokenizer}). The frozen decoder thresholds these probabilities at $\tfrac12$, so a given token grid always yields the same spike train (conditional MAP). Trial-to-trial variability and stochasticity are a product of our flow matching transformer, which we describe next.
%This thresholding is deterministic, delegating the trial-to-trial variability to the tokens themselves.

% the flow learns the joint distribution of tokens across neurons and windows.

% \subsection{Neural response tokenizer}
% \label{sec:tokenizer}
% \label{sec:representation}
% We use the single-neuron convolutional VAE tokenizer of a concurrent study \citep{anonymous2026tokenizers}, pretrained on nearly 20 billion spikes from several public and proprietary datasets to reconstruct 100\,ms-length windows at 1\,ms resolution.
% Each window is mapped using the encoder to a $D=16$-dimensional real-valued token.
% These tokens are decoded into per-millisecond spike logits for the observation model $p_{\mathrm{dec}}(\mathbf{Y}\mid u)$ under which spikes are
% independent Bernoulli samples given the token.
% The latent space of the VAE is regularized with KL divergence and SIGReg \citep{balestriero2025lejepa}.
% Each trial, when encoded, yields a grid of tokens $u=\text{Enc}(\mathbf{Y})\in\mathbb{R}^{N_s\times L\times D}$, where $L=T/100=2$ for the 200\,ms visual cortex experimental trials, and $L=10$ for the 1\,s auditory cortex trials.
% Because the tokenizer sees one unit and one window at a time, learning the dependencies between the units and 100\,ms windows is delegated to the flow model in the second stage, with the tokenizer frozen.
% See Appendix~\ref{app:tokenizer} for details.

\subsection{Conditional flow over the population token grid}
\label{sec:transformer}
\label{sec:joint_flow}

\begin{figure}[t!]
\centering
\vspace{-0.4cm}
\includegraphics[width=0.99\linewidth]{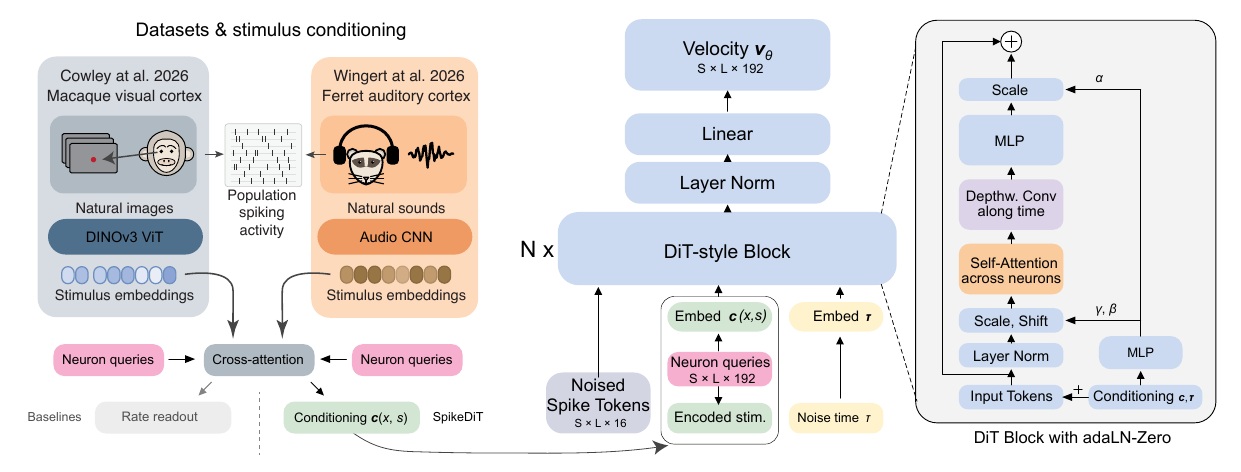}
\vspace{-0.1cm}
\caption{\textbf{The SpikeDiT architecture and dataset overview.} Left: DINOv3~\citep{simeoni2025dinov3} encodes images for the visual dataset~\citep{cowley2026compact}, and a convolutional network encodes sounds for the auditory dataset~\citep{wingert2026auditory}. Learned per-neuron queries cross-attend to the encoded stimulus to form the conditioning $c$. Up to this cross-attention readout, SpikeDiT and all baselines share the same stem.
Middle: Our latent flow transformer predicts the velocity $v_\theta$ of noised spike tokens.
Right: Our DiT-style block \citep{peebles2023dit} applies self-attention across units and depthwise convolution along
time, modulated per token by $c$ and $\tau$ through adaLN-Zero. 
}
\label{fig:fig_method}
\vspace{-0.3cm}
\end{figure}

Using the tokenizer's continuous representation, we learn $p_\theta(\mathbf{Z}\mid x,s)$, jointly modeling tokens across neurons and time. First, to condition the flow on the stimulus, a modality-specific encoder model extracts features from $x$ and pushes these into keys and values that feed into a cross-attention module with learnable, neuron-specific queries. The resulting cross-attention output is projected into conditioning vectors $c(x,s)$.
Next, we initialize a noisy token grid $\mathbf{Z}_\tau$ and add, for each token, the neuron-specific queries as a form of position embedding.
Then, given conditioning $c(x,s)$, the noisy token grid, and a denoising timestep $\tau\in[0,1]$, a DiT-style transformer~\citep{peebles2023dit} models the velocity field $v_\theta$ that guides generation (Figure~\ref{fig:fig_method}). Each block combines attention across neurons with convolution along temporal token positions. Conditioning enters at the input stage and through adaptive layer normalization in each layer, with modulation determined separately for each token by $c(x,s)$ and $\tau$.

We chose flow matching to follow the latent generative recipe of current image and video models~\citep{esser2024sd3}, reusing logit-normal flow-time sampling, off-the-shelf inverse-problem solvers~\citep{pouryaFlowerFlowMatchingSolver2025} for training-free completion, and rectified flow, whose few-step sampling allows backpropagation in training for better mean calibration (Section~\ref{sec:crps}).
During training, we pair the neural tokens $\mathbf{Z}_1=\mathbf{Z}$ with Gaussian noise $\epsilon\sim\mathcal{N}(0,I)$. We interpolate between Gaussian noise and the neural tokens and train the flow network to predict the velocity along these straight paths using a rectified flow-matching objective~\citep{lipman2023flow,liuFlowStraightFast2022}:

% We train the generator with rectified flow matching~\citep{liu2022flowstraightfastlearning,lipman2023flow}.
% Encoded responses $\mathbf{Z}_1=\mathrm{Enc}(\mathbf{Y})$ are paired with Gaussian noise $\epsilon\sim\mathcal{N}(0,I)$ and connected by straight interpolation paths.
% The network learns the velocity along these paths by minimizing:

\begin{equation}
\begin{aligned}
\mathbf{Z}_\tau &= (1-\tau)\epsilon+\tau\mathbf{Z}_1,\\
\mathcal{L}_{\mathrm{FM}}
&=
\mathbb{E}_{\tau,\epsilon,\mathbf{Z}_1}
\left[
\left\|
v_\theta(\mathbf{Z}_\tau,\tau,c(x,s))
-(\mathbf{Z}_1-\epsilon)
\right\|_2^2
\right].
\end{aligned}
\label{eq:flow_matching}
\end{equation}

To generate a population response, we integrate the learned velocity field from a Gaussian draw, then decode the resulting tokens into spike trains. Together, the flow and tokenizer decoder define:

\begin{equation}
p_\theta(\mathbf{Y}\mid x,s)
=
\int
p_{\mathrm{dec}}(\mathbf{Y}\mid\mathbf{Z})\,
p_\theta(\mathbf{Z}\mid x,s)\,
\mathrm{d}\mathbf{Z}.
\label{eq:joint_spike_law}
\end{equation}

Because thresholding adds no noise, $p_{\mathrm{dec}}(\mathbf{Y}\mid\mathbf{Z})$ is a point mass, and the flow transformer determines how spikes vary across trials and covary across neurons and time. We train the stimulus-conditioned flow on tokens (Eq.~\ref{eq:flow_matching}) and calibrate it on decoded counts (Section~\ref{sec:crps}).
Each generated sample is one population trial rather than a firing rate; firing rates and all other response statistics are estimated from repeated generations, similar to how PSTHs are estimated from recorded repeated trials.

\paragraph{Inference-time completion.}
Joint modeling also allows observed neural activity to constrain generation of the remaining response.
We use the Flower solver~\citep{pouryaFlowerFlowMatchingSolver2025} to condition generation on recorded activity from selected neurons or time intervals, completing the unobserved response without retraining.
Appendix~\ref{app:conditional_sampling} describes the conditioning procedure.

\subsection{Calibrating generation with projected CRPS}
\label{sec:crps}
Flow matching learns the distribution of latent tokens, while the response statistics of interest are measured on decoded spikes. In practice, training with flow matching alone produced overdispersed spike counts during generation, relative to real data (Section~\ref{sec:ablations}). We therefore calibrate flow matching with a projected continuous ranked probability score (CRPS, \citet{gneiting2007proper}) auxiliary loss, computed from generated responses during training. Our projection-based CRPS loss calibrates not just marginals, but also dependencies across units and time.

For a scalar observation $y$ and model samples $Z,Z'$, $\mathrm{CRPS}=\mathbb{E}|Z-y|-\tfrac{1}{2}\mathbb{E}|Z-Z'|$.
Minimizing CRPS mitigates both over- and under-dispersion and needs only one observed trial per stimulus, as required by our flow-matching objective. %therefore fitting the same supervision as flow matching.
However, when applied to each unit's spike count, CRPS has no notion of the shared neuronal population covariance. We therefore score fixed randomly-sampled scalar projections of the counts, exploiting that
$\mathrm{Var}(N_i+N_j)-\mathrm{Var}(N_i-N_j)=4\,\mathrm{Cov}(N_i,N_j)$.

At each training step, we generate
two independent banks of trials for the same stimulus by integrating the
learned field and decoding.
These trials, passed through the scalar projections, are used to compute the projected CRPS loss term.
We then backpropagate through the generation sequence back to the model parameters.
Our full training objective thus becomes
\begin{equation}
\mathcal{L}=\mathcal{L}_{\mathrm{FM}}+\alpha\sum_j w_j\,\mathcal{L}^{\mathrm{CRPS}}_j,
\label{eq:crps_objective}
\end{equation}
with weights $w_j$ fixed by gradient-norm calibration and a scalar dose
$\alpha$ (see appendix~\ref{app:flow_training} for details).

\section{Experiments}
\label{sec:experiments}
% We ask whether SpikeDiT keeps the stimulus-driven accuracy of
% encoding models while reproducing variability, and the timing that they
% cannot represent.

\subsection{Setup}
\label{sec:setup}
\paragraph{Datasets.}

We test SpikeDiT on two publicly available electrophysiology datasets, differing in both species and stimulus modality.

The visual dataset contains spike-sorted responses from area V4 in the visual cortex of three macaques, recorded with chronically implanted Utah arrays \citep{cowley2026compact}. Stimuli are mostly natural images from a large corpus. We use 37 sessions with about 100 units each (3,550 total), treated as distinct neurons across sessions. Analyses requiring repeats use images with at least six repeats, restricted to the 23 sessions with at least 30 such images. Following \citet{cowley2026compact}, we predict neuronal responses during the 200\,ms after image presentation onset.

The auditory dataset contains spike-sorted responses from primary and nonprimary auditory cortex in awake ferrets that are presented with natural sounds \citep{wingert2026auditory}. We use 67 recording sessions across four animals, with 3,259 total units. The auditory comparison in Table~\ref{tab:all_models} uses the 11-session panel selected for repeated presentations of the same sound sequences (Appendix~\ref{app:recipe}). Stimulus presentations consist of 18\,s-long sound sequences. We divide each presentation into 1\,s segments and predict responses for each 1\,s segment given the stimulus from both that segment and the one immediately preceding it. Because responses in the first second after sound onset are dominated by an onset transient, we score only the latter 16 segments from each presentation.

For both datasets, we represent neuronal data as binary spikes with a 1-ms resolution. In the visual dataset, every non-empty 1\,ms bin contained only a single spike. In the auditory training data, 0.045\% of non-empty bins contained multiple spikes.

% More details on each of the datasets, including dataset versions, preprocessing, session supports, repeat layouts, and split construction, can be found in Appendix~\ref{app:recipe}.

\paragraph{Baselines.}
\label{sec:baselines}
We compare SpikeDiT with a diverse set of baseline models and architectures. For a fair comparison, we used the same stimulus encoder and cross-attention readout architecture for each model. The Poisson encoder baseline, which is the strongest model type for stimulus-driven mean response prediction, samples independent spike counts given the predicted rates. The Schmidt model~\citep{schmidt2025dynamic} adds a latent state shared by the neurons and drawn independently in each time bin. FlowFA~\citep{bashiri2021flow} models a single count per neuron per trial. We extend it to a sequence of counts by giving each shared factor a trajectory over the response window. We called the resulting model Temporal FlowFA:
\begin{equation}
v_{i,t}=\mu_{i,t}(x,s)+\sum_{k=1}^{K}L_{ik}\,(\Phi a_k)_t+\epsilon_{i,t},
\qquad a_k\sim\mathcal{N}(0,K_k),
\label{eq:temporal_flowfa}
\end{equation}
where $v_{i,t}$ is unit $i$'s transformed count in bin $t$, $L_{ik}$ the weight for factor $k$, and $\Phi a_k$ the factor's trajectory in a temporal basis.
We can then recover the counts through FlowFA's neuron-wise marginal transforms.
See Appendix~\ref{app:baselines} for implementation details, and Appendix~\ref{app:model_comparison} for a comparison between the generative assumptions of all models.
We compare all models on a common 20\,ms grid for count statistics. For the 1\,ms timing analysis, we distribute spikes from the count baselines uniformly at random within each 20\,ms bin, preserving the sampled count. We also train point-process baselines at 1\,ms (Appendix~\ref{app:glm}).

\paragraph{Implementation and evaluation.}
We evaluate all models on matched neurons, stimuli, and repeats on a held-out test set. We measure mean prediction by count-rate correlation, temporal PSTH correlation and noise-corrected squared correlation~\citep{pospisil2021}, then examine count variability, spike timing and completion (Appendices~\ref{app:metrics} and~\ref{app:conditional_sampling}).

\paragraph{Training.}
\label{sec:training}
We trained all models with AdamW~\citep{loshchilov2019adamw}. For each model and dataset we selected the peak learning rate with the highest noise-corrected $R^2$ and used that fit for all its metrics (Appendix~\ref{app:lr_sweep}). Table~\ref{tab:hparams} and Appendix~\ref{app:flow_training} give the architecture, calibration weights and training settings.

\subsection{Mean responses and shared variability across repeated stimuli}
\label{sec:results}
\begin{figure}[t]
\vspace{-0.3cm}
\centering
\includegraphics[width=0.99\linewidth]{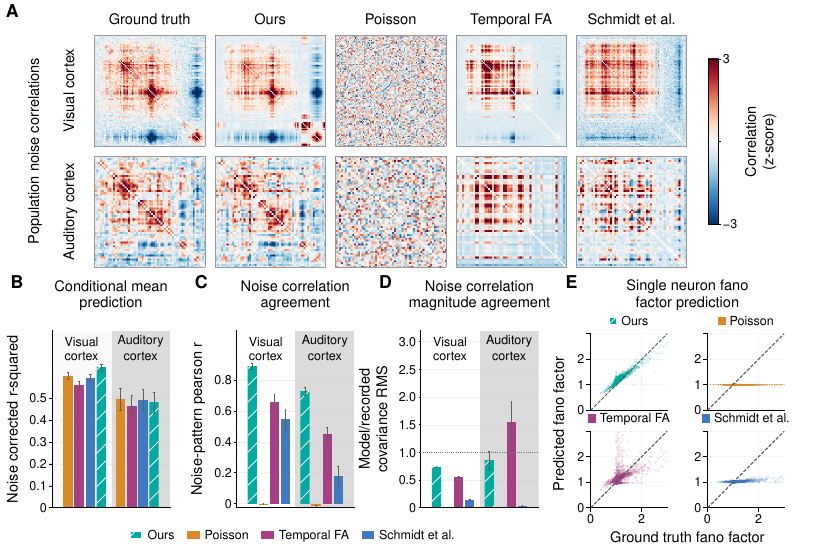}
%\vspace{-0.2cm}
\caption{\textbf{Shared population variability and marginal firing
statistics.} Noise-correlation matrices for one visual cortex (top) and one auditory cortex (bottom) session, z-scored within
each matrix.
(B) Conditional-mean prediction on visual and auditory recordings: noise-corrected squared correlation.
(C) Off-diagonal noise-correlation pattern agreement with the recording.
(D) Covariance amplitude relative to the recording; dotted line: ratio of one.
(E) Predicted versus recorded per-neuron Fano factor, all visual cortex sessions. 
Dashed lines show identity. Bars in (B--D): mean $\pm1$ s.e.m.\ across sessions.}
\label{fig:shared-and-marginals}
\end{figure}

% \aigenerated{All results below come from the primary SpikeDiT model of each
% dataset (Section~\ref{sec:setup}) and $K=256$ samples per condition. Cowley
% numbers are validation results over 37 sessions and three animals, with 23
% sessions for shared variability and timing; final Wingert evaluation uses the
% full test dataset.}
For each repeated image or sound, we averaged generated spike trains to predict the mean response. To measure \emph{noise correlations}, we subtracted each neuron's mean count for each stimulus and estimated the covariance of the remaining count fluctuations across repeats~\citep{cohen2011measuring}. We averaged these covariances across stimuli before converting them to correlations, once for the recorded spikes and once for the generated spikes (Eq.~\ref{eq:metrics-cov}). SpikeDiT was competitive on mean prediction and had the highest agreement with the recorded noise-correlation pattern on both datasets (Figure~\ref{fig:shared-and-marginals}B,C, Table~\ref{tab:all_models}). For example, in auditory cortex the correlation between predicted and recorded patterns was $0.729$ for SpikeDiT and $0.454$ for Temporal FlowFA (paired sessions, Holm-adjusted $p=0.0049$).

\paragraph{Mean prediction from averaged samples.}
\label{par:means}
\label{sec:means}
Mean accuracy differed somewhat across the two areas. In the 37 visual sessions, SpikeDiT had the highest noise-corrected $R^2$, count-rate correlation and temporal PSTH correlation among the models with the same stimulus backbone. In auditory cortex the Poisson encoder had the highest noise-corrected $R^2$ ($0.496$), followed by the Schmidt model ($0.490$) and SpikeDiT ($0.480$; Table~\ref{tab:all_models}).

\vspace{-0.15cm}

% \begin{figure}[t]
% \centering
% \includegraphics[width=\linewidth]{figures/figure_2_means_v0.pdf}
% \caption{\textbf{Conditional-mean prediction across visual and auditory
% recordings.} spike-rate correlation (A), temporal PSTH correlation (B), and
%  Conditional-mean prediction across visual and auditory
% recordingsnoise-corrected squared correlation to measure the accuracy of  (C) measure complementary aspects of the
% conditional mean response to a stimulus. All rates are calculated for 20\,ms bins, which all models except our SpikeDiT were directly trained for. Because our model samples spike trains, we sample each response 256 times to obain the average response within the same 20\,ms bins. SpikeDiT matches or exceeds the conditional-mean prediction in all comparisons.
% %\drafttodo{Double check and clearly explain error bars.
% }
% \label{fig:means}
% \end{figure}

\paragraph{Pattern and magnitude of shared variability.}
\label{par:shared}
\label{sec:shared}
The Poisson encoder can reach high mean accuracy even though it samples each neuron independently. Temporal FlowFA and the Schmidt model can also predict which pairs of neurons covary. Across the 23 visual cortex sessions with repeated images, their noise-correlation pattern agreements were $0.662$ and $0.546$, respectively, compared with $0.890$ for SpikeDiT (Figure~\ref{fig:shared-and-marginals}A,C). Paired comparisons on held-out images also favored SpikeDiT (Appendix~\ref{app:noise_tests}).

Pattern agreement measures whether the same neuron pairs fluctuate together in the samples and recordings. A model can recover that pattern while making all the fluctuations too small. We therefore also measured the magnitude of the off-diagonal covariance. In visual cortex, SpikeDiT came closer to the recording than either latent-variable model. In auditory cortex, the paired difference in magnitude error between SpikeDiT and Temporal FlowFA was not significant (Figure~\ref{fig:shared-and-marginals}D, Appendix~\ref{app:noise_tests}).

\paragraph{Variability of individual neurons.}
\label{par:marginals}
\label{sec:marginals}
The recordings also varied in how much each neuron's own count fluctuated across repeats. In the visual recordings, the correlation between predicted and recorded Fano factors was $0.96$ for SpikeDiT, $0.11$ for Temporal FlowFA and $0.71$ for the Schmidt model (Figure~\ref{fig:shared-and-marginals}E). SpikeDiT also recovered the differences among auditory neurons most accurately (Figure~\ref{fig:app-fano-factor}).

To compare models at the same count resolution, we summed SpikeDiT's millisecond spikes in 20\,ms bins. Training the count baselines at finer resolutions did not close the gap in noise-correlation pattern agreement on either dataset. As their training bins narrowed, the Schmidt model's shared covariance approached zero and Temporal FlowFA overestimated dispersion (Table~\ref{tab:bin_width}). This sweep varied the training resolution of the baselines. Training SpikeDiT directly on coarse counts remains an open comparison.
% \drafttodo{Insert the final Cowley validation and full-dataset Wingert test
% comparisons for SpikeDiT, the vanilla flow, and the strongest baseline,
% including the Fano pattern correlations across neurons.}

% \vspace{-0.8em}

\begin{table}[!t]
\centering
\caption{\textbf{Population responses to repeated stimuli.} Within each dataset, every model is evaluated on the same sessions. Columns give noise-corrected $R^2$, noise-correlation pattern agreement, covariance magnitude relative to the recording, raw cross-correlogram agreement (CCG), residual CCG fraction explained (FE), and autocorrelogram agreement (ACG) at lags of 3 to 50\,ms. Bold marks the highest score in each column, or the smallest mean absolute log error for magnitude. Standard errors are in Table~\ref{tab:app-timing-glm}.}
\label{tab:all_models}
\small
\setlength{\tabcolsep}{4pt}
\begin{tabular*}{\linewidth}{@{\extracolsep{\fill}}lrrrrrr@{}}
\toprule
& Mean & Noise corr. & Covariance & Raw & Residual & Within-neuron \\
Model & $R^2$ & pattern $r$ & magnitude & CCG $r$ & CCG FE & ACG $r$ \\
\midrule
\multicolumn{7}{l}{\emph{Visual cortex (23 sessions)}} \\
SpikeDiT & $\mathbf{0.627}$ & $\mathbf{0.890}$ & $\mathbf{0.736}$ & $\mathbf{0.835}$ & $\mathbf{0.787}$ & $0.548$ \\
Temporal FlowFA & $0.544$ & $0.662$ & $0.549$ & $0.612$ & $0.371$ & $\mathbf{0.601}$ \\
Schmidt model & $0.569$ & $0.546$ & $0.144$ & $0.765$ & $0.308$ & $0.561$ \\
Poisson (20\,ms) & $0.590$ & $-0.002$ & $0.008$ & $0.695$ & $0.000$ & $0.431$ \\
Poisson (1\,ms) & $0.498$ & $-0.002$ & $0.008$ & $0.825$ & $-0.001$ & $0.477$ \\
\quad + spike history & $0.498$ & $-0.004$ & $0.008$ & $0.821$ & $0.000$ & $0.552$ \\
\quad + coupling & $0.498$ & $0.293$ & $0.019$ & $0.821$ & $0.020$ & $0.519$ \\
\midrule
\multicolumn{7}{l}{\emph{Auditory cortex (11 sessions)}} \\
SpikeDiT & $0.480$ & $\mathbf{0.729}$ & $\mathbf{0.861}$ & $\mathbf{0.548}$ & $\mathbf{0.143}$ & $0.293$ \\
Temporal FlowFA & $0.465$ & $0.454$ & $1.547$ & $0.377$ & $-2.852$ & $0.431$ \\
Schmidt model & $0.490$ & $0.177$ & $0.032$ & $0.454$ & $0.107$ & $0.093$ \\
Poisson (20\,ms) & $\mathbf{0.496}$ & $-0.017$ & $0.005$ & $0.434$ & $0.000$ & $0.125$ \\
Poisson (1\,ms) & $0.475$ & $-0.021$ & $0.005$ & $0.437$ & $-0.001$ & $0.127$ \\
\quad + spike history & $0.472$ & $-0.017$ & $0.004$ & $0.433$ & $0.000$ & $\mathbf{0.783}$ \\
\quad + coupling & $0.471$ & $0.289$ & $0.031$ & $0.493$ & $0.052$ & $0.763$ \\
\bottomrule
\end{tabular*}
\end{table}

\subsection{What does joint generation contribute?}
\label{sec:ablations}
The gap between mean prediction and shared variability let us test which parts of SpikeDiT each requires. In the visual recordings, we kept the spike representation fixed and changed how the model generated the tokens or calibrated the decoded counts (Table~\ref{tab:ablation}).

% \aigenerated{Two ablations test the two components that distinguish SpikeDiT
% from a standard latent flow transformer, the calibration term and the
% regularized tokenizer (Table~\ref{tab:ablations}). The per-neuron flow
% ablation, which removes joint generation, is reported in
% Appendix~\ref{app:ablations}.}

\begin{table}[!b]
\vspace{-0.5cm}
\centering
\caption{Ablating joint generation, flow matching, the auxiliary objective and the tokenizer on the visual cortex dataset.
Values are means over sessions $\pm$ s.e.m.}
\label{tab:ablation}
\small
\setlength{\tabcolsep}{4pt}
\begin{adjustbox}{max width=\textwidth}
\begin{tabular}{lccccc}
\toprule
& Noise-corrected & Predicted / recorded & Fano & Noise-correlation & Off-diagonal cov. \\
& $R^2$ & spike count & factor & pattern $r$ & magnitude \\
\midrule
Recording                                 & ---                        & $1.000$                    & $1.220 \pm 0.049$ & ---             & $1.000$ \\
\midrule
SpikeDiT                                  & $\mathbf{0.638 \pm 0.016}$ & $0.995 \pm 0.002$ & $1.271 \pm 0.030$ & $0.890 \pm 0.019$ & $0.736 \pm 0.010$ \\
\;\; -- Joint generation (per-neuron head) & $0.625 \pm 0.016$ & $0.991 \pm 0.002$ & $1.189 \pm 0.026$ & $0.000 \pm 0.003$ & $0.009 \pm 0.001$ \\
\;\; -- Flow matching (latent Gaussian) & $0.434 \pm 0.016$ & $0.879 \pm 0.005$ & $2.861 \pm 0.051$ & $0.694 \pm 0.031$ & $\mathbf{0.983 \pm 0.042}$ \\
\;\; -- CRPS calibration                  & $0.526 \pm 0.019$ & $2.092 \pm 0.115$ & $1.567 \pm 0.041$ & $0.248 \pm 0.076$ & $3.985 \pm 0.636$ \\
\;\; -- Tokenizer regularization   & $0.360 \pm 0.012$ & $1.679 \pm 0.014$ & $3.415 \pm 0.168$ & $0.409 \pm 0.040$ & $1.178 \pm 0.152$ \\
\bottomrule
\end{tabular}
\end{adjustbox}
\end{table}

\label{par:abl_independent}
Generating each neuron's tokens with its own flow preserved much of the mean accuracy. Noise-corrected $R^2$ was $0.625$, compared with $0.638$ for the joint flow. The independent flows also captured the typical marginal properties of variability of individual neurons across repeats: the recorded Fano factors had a Pearson correlation of $r=0.907$ for the independent flows and $r=0.961$ for the joint flow.
However, modeling neurons independently given the stimulus removed shared fluctuations: noise-correlation pattern agreement fell from $0.890$ for the joint flow to $0$.
% Generating each neuron's tokens with its own flow preserved much of the mean accuracy. Noise-corrected $R^2$ was $0.625$, compared with $0.638$ for the joint flow. The independent flows also gave realistic mean counts and Fano factors. Since they sample independently given the stimulus, however, a fluctuation in one neuron carries no information about a fluctuation in another.

\label{par:abl_gaussian}
Allowing neurons to vary together did not by itself recover the observed pattern. A stimulus-conditioned Gaussian generator with a low-rank shared factor used the same tokenizer, transformer backbone and count calibration (Appendix~\ref{app:latent_gaussian}). Its overall covariance magnitude was closer to the recording than SpikeDiT's, yet it assigned that covariance less accurately across pairs. It also underestimated spike counts, overestimated their dispersion and predicted the mean less accurately in every visual session.

\label{par:abl_crps}
Even the joint flow was sensitive to how well its decoded counts matched the data. Training with the flow-matching loss alone roughly doubled the predicted counts. Adding the projected CRPS term brought them close to the recorded counts, improved mean prediction in every visual session and raised noise-correlation pattern agreement from $0.248$ to $0.890$.

\paragraph{Choice of spike representation.}
\label{par:abl_tokenizer}
\label{par:abl_dataset_tokenizers}
The previous controls used the same frozen tokenizer, fitted on independent data. We next asked whether fitting the tokenizer to each target dataset would improve the predictions. We trained one on each target dataset's training split, froze it and refit the generator. In visual cortex, mean accuracy increased slightly ($R^2$ of $0.648$ versus $0.638$) and pattern agreement was $0.890$ with either tokenizer. In auditory cortex neither measure changed significantly (Appendix~\ref{app:dataset_tokenizers}). A shared pre-trained tokenizer therefore spares a separate fit on each new dataset. The representation itself still mattered. A less regularized tokenizer with similar reconstruction accuracy gave worse count and dispersion calibration in the visual recordings (Table~\ref{tab:ablation}, Appendix~\ref{app:tokenizer_ablation}).

A different way to generate a population trial is to encode all neurons in one latent representation for each session. We tested this alternative with an LDNS-style model~\citep{kapoor2024ldns} that uses the original population autoencoder and stimulus-conditioned flow matching fitted separately per session. On the four sessions tested (one seed per model), SpikeDiT trained across sessions had higher rate, PSTH and noise-correlation pattern agreement (Table~\ref{tab:ldns_style}, Appendix~\ref{app:ldns_style}). Because the population autoencoder is tied to the neurons of one recording, this comparison includes the benefit of pooling training data across sessions, whose contribution we could not isolate.

\subsection{The timing of shared fluctuations}
\label{par:timing}
\label{sec:timing}
Two neurons can fire more on the same trial without firing at the same moment. To ask whether SpikeDiT also recovers the relative timing of their spikes, we compared recorded and generated cross-correlograms (CCGs) at 1\,ms resolution. Our coupling GLM uses spike-history and coupling filters~\citep{pillow2008spatiotemporal}. We first fit the stimulus drive with a 1\,ms Poisson encoder, then fit the filters for each session with that drive fixed (Appendix~\ref{app:glm}). When generating a trial, these GLMs condition on their own sampled spikes. SpikeDiT instead learns the stimulus readout and the joint population response together on the frozen spike representation.

In visual cortex, SpikeDiT and the coupling GLM predicted the raw CCGs with comparable accuracy, but even the independent 1\,ms Poisson encoder scored well (Table~\ref{tab:all_models}). Neurons driven by the same image can have similar response timing across repeats. Subtracting each neuron's mean response to that image removes this contribution. We measured the fraction of the residual CCG explained, where zero corresponds to a model with no residual covariance and one to a perfect match. SpikeDiT scored $0.787$ against $0.020$ for the coupling GLM and was higher in all 23 sessions (Table~\ref{tab:app-timing-glm-wins}). In auditory cortex SpikeDiT had higher raw CCG agreement than the coupling GLM. To isolate timing finer than the count bins, we subtracted the residual CCG expected after jittering spike times within 20\,ms intervals. On this finer measure the two models were comparable (Appendix~\ref{app:timing-glm}).

\begin{figure}[!t]
\vspace{-0.2cm}
\centering
\includegraphics[width=0.99\linewidth]{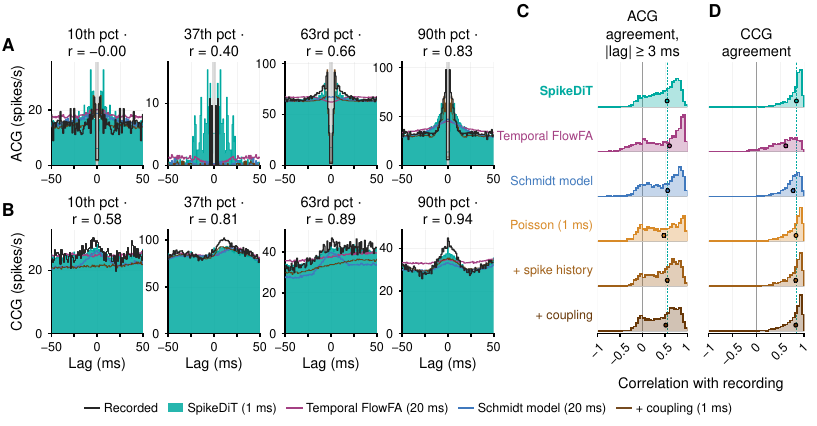}
%\vspace{-0.4cm}
\caption{\textbf{Spike timing within and between neurons in macaque visual cortex.}
(A) Autocorrelograms of example visual cortex units at the 10th, 37th, 63rd, and 90th percentiles of
SpikeDiT's ACG-shape agreement $r$; lags below 3\,ms (grey) are excluded.
(B) Raw cross-correlograms for example neuron pairs.
(C-D) Distributions of ACG and CCG shape agreement over units and unit pairs. Baseline 20\,ms counts are
placed at random within each bin. Markers show the mean $\pm$ s.e.m.\ of session medians.}
\label{fig:spike_timing}
\vspace{-0.4cm}
\end{figure}

The ranking changed when we asked about timing within the \emph{same} neuron. At lags of 3 to 50\,ms, SpikeDiT and the spike-history GLMs reproduced visual cortex autocorrelograms (ACGs) with comparable accuracy. The GLMs were more accurate in auditory cortex, and their ACG agreement was higher on both datasets when we included the shortest lags, where refractoriness dominates (Table~\ref{tab:app-timing-glm}). Figure~\ref{fig:spike_timing} shows the visual correlograms, and Figure~\ref{fig:app-spike-timing-auditory} shows the auditory examples.

We also compared correlograms on the native 20\,ms grid of the count baselines, summing the millisecond spikes from the recording and from SpikeDiT within each bin (Table~\ref{tab:acg20}). On the longer sound segments, SpikeDiT had the closest agreement with both the recorded ACGs and CCGs among the count models compared. On the short visual trials the models were difficult to distinguish at this resolution. A reference that preserved only the image-evoked firing rates already reproduced much of the recorded correlogram.

\subsection{Observing neurons helps predict others on the same trial}
\label{par:completion}
\label{sec:conditional_completion}
\label{sec:res_conditioning}
\begin{figure}[!b]
\centering
\begin{minipage}[c]{0.5\linewidth}
\includegraphics[width=\linewidth]{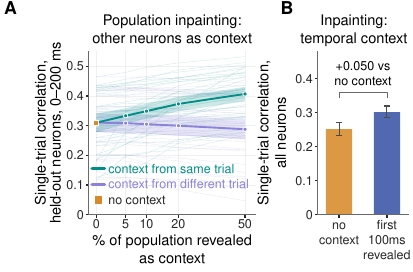}
\end{minipage}\hfill
\begin{minipage}[c]{0.47\linewidth}
\caption{\textbf{Generative population inpainting.}
(A) Single-trial count correlation for the hidden half of the population as more of the population is revealed, from the same trial or from a different repeat.
(B) Single-trial count correlation for 100--200\,ms, with no context or with the first 100\,ms revealed.
Thin lines: sessions; thick lines and bars: mean across sessions; bands and error bars: 95\% paired bootstrap confidence intervals over sessions.}
\label{fig:dose_and_time}
\end{minipage}
\end{figure}

Shared fluctuations matter for a single trial if observing some neurons tells us how others responded on that presentation. We tested this in the visual recordings by revealing some neurons' spike trains and asking SpikeDiT to complete the rest. The Flower solver~\citep{pouryaFlowerFlowMatchingSolver2025} constrains samples from the fitted flow to agree with the observations (Figure~\ref{fig:dose_and_time}, Appendix~\ref{app:conditional_sampling}).

Revealing half the neurons improved the correlation between predicted and recorded single-trial counts in the held-out population by $0.097$. Responses from a different repeat of the same image gave no such gain. The identity of the trial therefore mattered even when the stimulus was held fixed. Earlier spikes on the same trial also carried information. Revealing the first 100\,ms improved count correlation for the next 100\,ms from $0.253$ to $0.303$.

Completion is not unique to SpikeDiT. Both latent-variable models use observed neurons to infer their shared state and improve predictions for the rest. However, SpikeDiT gave the most accurate predictions at every same-trial reveal fraction and for the held-out time window (Table~\ref{tab:completion_baselines}).

\section{Discussion}
\label{sec:discussion}

Neural encoding models are commonly judged by mean-response prediction. Here, we model the full stimulus-conditioned distribution of population \emph{spike trains} at 1~ms resolution. We use a frozen spike tokenizer and fitted separate stimulus encoders and generators for macaque visual cortex and ferret auditory cortex. In both datasets, SpikeDiT predicts the mean competitively and recovers the noise-correlation pattern more accurately than all latent-variable baselines.

The Poisson encoder captured much of this stimulus-locked timing in visual cortex. After subtracting each image's mean response, SpikeDiT recovered more of the residual cross-correlogram than the coupling GLM. In auditory cortex, SpikeDiT reproduced the raw cross-correlograms more accurately. The two models were comparable after accounting for coincidences expected from counts in 20\,ms intervals. In both datasets, the spike-history GLMs matched autocorrelograms more closely when the shortest lags were included.

Our controls show why agreement on the mean is insufficient. Independent per-neuron flow models predict the mean activity equally well, but are unable to recover noise correlations. Using the same tokenizer, a low-rank Gaussian generator achieves similar performance to SpikeDiT in the recorded covariance magnitude, yet attributed that covariance less accurately to individual pairs. Lastly, SpikeDiT is also able to recover single neuron firing statistics, such as the Fano factors while slightly overestimating their average (Table~\ref{tab:ablation}).

\paragraph{Limitations.} The flexibility of our framework has four main costs. First, the model has no tractable likelihood. Its marginals can be estimated only approximately, so we compare statistics of generated and recorded responses, each testing one aspect of the distribution~\citep{bashiri2021flow}. Estimating the mean itself requires repeated sampling, while a Poisson encoder returns it in one forward pass. Second, the model has no explicit trial-level state that can be related to behavior, as in latent-variable models~\citep{bashiri2021flow,schmidt2025dynamic}. Third, predicting unobserved neurons from observed ones is exact in Gaussian latent models~\citep{yu2009gaussian,bashiri2021flow}, whereas our model approximates it by constraining generation to match the observed neurons~\citep{pouryaFlowerFlowMatchingSolver2025}. Fourth, the model is bounded by tokenizer reconstruction. Its 1\,ms grid allows at most one spike per neuron per bin and discards timing below 1\,ms. The stimulus encoder uses future context within the response window, so it describes acausal encoding. Each model was trained with a single seed, so intervals across sessions do not measure variability across training runs.

\paragraph{Conclusion.} Given a stimulus, our framework can generate repeated population responses at millisecond resolution. Across visual and auditory cortex, the same simulated trials captured both the mean response and which neurons fluctuated together across repeats.

SpikeDiT learned this structure from individual population responses, without repeat labels or a target noise-correlation matrix. This matters when recording time must be divided between presenting more stimuli and repeating the same ones. Simulated trials could help an experimenter estimate how many repeats are needed to measure a pair's noise correlation with a given precision.

\clearpage
\bibliography{iclr2027_conference}
\bibliographystyle{iclr2027_conference}
\clearpage
\appendix
% \section{Extended related work}\label{app:extended_related_work}
\setcounter{figure}{0}
\setcounter{table}{0}
\renewcommand{\thefigure}{S\arabic{figure}}
\renewcommand{\thetable}{S\arabic{table}}

\clearpage

\section{Comparison of population generative models}
\label{app:model_comparison}

For stimulus $x$, recording sessions $s$, and $\mathbf{Y}\in\{0,1\}^{N_s\times T}$ the binary population response on a 1\,ms grid, the Poisson, Temporal FlowFA and Schmidt models all have a native resolution of 20\,ms bins, while FlowFA predicts a single response per window (200\,ms). In the corresponding sections, we use $\tilde{t}$ to indicate the bin indices on these coarser grids, $\tilde y_{i,\tilde{t}}\in\mathbb{N}_0$ for the spike count of unit $i$ in bin
$\tilde{t}$, and
$\tilde{\mathbf Y}=\{\tilde y_{i,\tilde{t}}\}\in\mathbb{N}_0^{N_s\times\tilde T}$
for the binned response, where $\tilde{T}$ is the number of bins per response
window.

\paragraph{Independent Poisson.}
The Poisson baseline has no shared stochastic component: it treats every unit and bin (20\,ms) as conditionally independent given the stimulus,
\begin{equation*}
\tilde y_{i,\tilde t}\mid x,s\;\sim\;\operatorname{Poisson}\bigl(\lambda_{i,\tilde t}(x,s)\bigr),
\end{equation*}
where $\lambda_{i,\tilde t}$ is the predicted rate in bin $\tilde t$. Each count's variance equals its mean.

\paragraph{FlowFA \citep{bashiri2021flow}.}
FlowFA models a single count, $\tilde y_i$, per unit per response window
($\tilde T=1$). Each trial draws a latent response in a Gaussian space,
\begin{equation*}
v_i=\mu_i(x,s)+c_i^\top z+\epsilon_i,\qquad
z\sim\mathcal N(0,I_K),\quad \epsilon_i\sim\mathcal N(0,\psi_i),
\end{equation*}
so that
$\mathbf v\sim\mathcal N\bigl(\boldsymbol\mu,\,CC^\top+\operatorname{diag}\boldsymbol\psi\bigr)$
with loadings $c_i\in\mathbb R^K$ (learned per session) forming the rows of $C$. A fixed marginal transform maps this latent response to a non-negative continuous
response which is then quantised
to a count, $\tilde y_i=\bigl\lfloor g_i^{-1}(v_i)\bigr\rfloor$ (here $g$ is the square root). A single
$K$-dimensional latent $z$ drawn once per trial is shared by all units, giving
shared variability across units through the low-rank covariance $CC^\top$.
Because the model has no time axis, it represents no variability across time,
and its dependence is restricted to Gaussian, low-rank structure on the
square-root-transformed window counts $v_i$.

\paragraph{Temporal FlowFA.}
Temporal FlowFA extends FlowFA to $\tilde T$ time bins by giving each
shared factor a smooth random time course,
\begin{equation*}
v_{i,\tilde t}=\mu_{i,\tilde t}(x,s)+\sum_{k=1}^{K}L_{ik}\,h_k(\tilde t)+\epsilon_{i,\tilde t},\qquad
\mathbf h_k=\Phi\,\mathbf a_k,\quad \mathbf a_k\sim\mathcal N(0,\Sigma_k),\quad
\epsilon_{i,\tilde t}\sim\mathcal N(0,\psi_i),
\end{equation*}
with counts $\tilde y_{i,\tilde t}=\lfloor g_i^{-1}(v_{i,\tilde t})\rfloor$ after the
same dequantization. Here $L_{ik}$ are signed loadings,
$\Phi\in\mathbb R^{\tilde T\times Q}$ is a fixed smooth temporal basis with $Q$
degrees of freedom per factor, $\Sigma_k$ is a learned $Q\times Q$ covariance, and
the private variance $\psi_i$ and the learned log transform $g_i$ are shared
across bins; the predicted rate sets the median of the transformed response
rather than its mean. The $K$ latent time courses drawn on each trial couple
units and bins jointly, with covariance
$\operatorname{Cov}(v_{i,\tilde t},v_{j,\tilde r})=\sum_k L_{ik}L_{jk}\,[\Phi\Sigma_k\Phi^\top]_{\tilde t\tilde r}
+\delta_{ij}\delta_{\tilde t\tilde r}\psi_i$, whose shared term has rank at most $KQ$. This dependence
is restricted to Gaussian, low-rank spatiotemporal structure after the marginal
transform, with temporal structure limited to the span of $\Phi$.

\paragraph{\citet{schmidt2025dynamic}.}
The Schmidt model draws an independent shared state in every bin,
\begin{equation*}
\tilde y_{i,\tilde t}\mid x,s,z_{\tilde t}\;\sim\;p_{\mathrm{obs}}\bigl(\,\cdot\mid\lambda_{i,\tilde t}\bigr),\qquad
\lambda_{i,\tilde t}=\ell\bigl(f_{i,\tilde t}(x,s),\,w_i^\top z_{\tilde t}\bigr),\qquad
z_{\tilde t}\overset{\text{iid}}{\sim}\mathcal N(0,I_K),
\end{equation*}
where $f_{i,\tilde t}$ is the stimulus drive, $w_i\in\mathbb R^K$ are unit loadings,
$\ell$ combines drive and latent into a rate, and $p_{\mathrm{obs}}$ is a count
observation model applied independently given $z_{\tilde t}$. Marginalising the
$K$-dimensional state induces shared variability across units within a bin. Because
$z_{\tilde t}$ and $z_{\tilde r}$ are independent for $\tilde t\neq\tilde r$ under
the prior, however, shared fluctuations are not correlated across time, and
observations are conditionally independent given the state.

\paragraph{LDNS \citep{kapoor2024ldns}.}
\hypertarget{ldns-observation}{LDNS} encodes the binned population response of one dataset into a low-dimensional latent time series with an autoencoder trained on that dataset, generates this latent with a diffusion model conditioned on low-dimensional behavioral variables $b$ such as reach direction or hand velocity, and decodes it to Poisson rates on counts binned at 5\,ms or coarser,
\begin{equation*}
\tilde y_{i,\tilde t}\mid z\;\sim\;\operatorname{Poisson}\bigl(\lambda_{i,\tilde t}(z)\bigr),\qquad z\sim p_\theta(z\mid b).
\end{equation*}
All dependence across units passes through the population latent $z$, and units are conditionally independent given it. Single-neuron timing is recovered by a spike-history observation model fitted after the autoencoder. Appendix~\ref{app:ldns_style} compares SpikeDiT with an LDNS-style model adapted to stimulus conditioning.

\paragraph{SpikeDiT (ours).}
SpikeDiT generates the 1\,ms response jointly,
\begin{equation*}
u_0\sim\mathcal N(0,I),\qquad
\dot u_\tau=v_\theta\bigl(u_\tau,\tau,c(x,s)\bigr),\qquad
\mathbf Y\sim p_{\mathrm{dec}}(\,\cdot\mid u_1),
\end{equation*}
where $u\in\mathbb R^{N_s\times T_z\times D}$ is the token grid of
Section~\ref{sec:tokenizer}, $v_\theta$ is the learned velocity field, and
$p_{\mathrm{dec}}$ is the frozen tokenizer decoder. SpikeDiT does not parameterize a low-dimensional shared state. It generates all tokens jointly, so its dependence across neurons and time is not restricted to a prescribed covariance form, but is limited only by the capacity of the flow and by what the frozen tokenizer can represent.

\FloatBarrier

\section{Probabilistic baseline implementations}
\label{app:baselines}

Here we provide the architectural and implementation details for each
baseline. All baseline models use the same stimulus-encoder described for
SpikeDiT, and the same cross-attention readout, adding unique output heads on
top of the readout (and trained separately end-to-end). Baselines share SpikeDiT's optimizer and schedule (AdamW, $\beta=(0.9,0.999)$, weight decay 0.01, a peak learning rate chosen per model (Appendix~\ref{app:lr_sweep}) with linear warm-up and cosine decay to $10^{-5}$, bf16 mixed precision, gradient clipping at 1.0; Table~\ref{tab:hparams}), except for training length and, on the auditory dataset, batch size and warm-up length.

Unlike SpikeDiT, the baselines feed a single query per neuron to the
cross-attention (instead of tiling queries along the temporal dimension),
yielding one readout vector $o_i\in\mathbb R^{d_q}$ per unit and window. On
Wingert, the readout is applied separately in non-overlapping 100\,ms
sub-chunks $w$ of the 1\,s target segment. Each baseline maps these vectors to
the stimulus-dependent parameters of its response distribution, one value
$\eta_{i,\tilde t}$ per output bin: on Cowley, a linear projection
$W\in\mathbb R^{\tilde T\times d_q}$ shared across neurons and sessions maps
$o_i$ to the trial's bins (ten 20\,ms bins, or a single 200\,ms bin for FlowFA),
while on Wingert a shared FiLM-modulated residual MLP
\citep{perez2017filmvisualreasoninggeneral}, conditioned on the unit's query,
maps each $o_{i,w}$ to five 20\,ms bins from its sub-chunk (which FlowFA then
sums over each 200\,ms window). Both add a per-unit bias $b_i$. Every baseline
then passes $\eta_{i,\tilde t}$ through a Softplus activation function, with
$\beta$ of $0.1$ or $1$ on Cowley and Wingert, respectively.

\paragraph{Independent Poisson.}
The Poisson baseline (Appendix~\ref{app:model_comparison}) is trained with the
Poisson negative log-likelihood, averaged over all units and bins in a batch,
\begin{align*}
\mathcal L_{\mathrm{Pois}}&=\bigl\langle\,\lambda_{i,\tilde t}-\tilde y_{i,\tilde t}\log\lambda_{i,\tilde t}\,\bigr\rangle_{i,\tilde t},
\end{align*}
with the Softplus outputs serving as the predicted rates,

\begin{align*}
\lambda_{i,\tilde t}&=\operatorname{softplus}_\beta(\eta_{i,\tilde t}).
\end{align*}

For Cowley we train for 60
epochs. As in SpikeDiT, 2\,s of stimulus are presented for Wingert but only the
final 1\,s of predicted responses are included in the loss. Samples are
independent Poisson counts drawn from these rates.

\paragraph{FlowFA.}
FlowFA is trained with the exact
Gaussian negative log-likelihood of the dequantised, square-root-transformed counts
$v_i=g(\tilde y_i+\upsilon_i)$ , $\upsilon_i\sim\mathcal U[0,1)$ (see Appendix~\ref{app:model_comparison}), including the
log-Jacobian of the transform, which lower-bounds the count likelihood:
\begin{align*}
\mathcal L_{\mathrm{FA}}&=-\log\mathcal N\bigl(\mathbf v;\,\boldsymbol\mu,\,CC^\top+\operatorname{diag}\boldsymbol\psi\bigr)-\sum_i\log g'(\tilde y_i+\upsilon_i),
\end{align*}
with the Softplus outputs, summed over the response window, giving each unit's Gaussian
mean in square-root space,

\begin{align*}
\mu_i&=\textstyle\sum_{\tilde t}\operatorname{softplus}_\beta(\eta_{i,\tilde t}).
\end{align*}

On Cowley the response window is the 200\,ms trial and $\tilde T=1$, so
$\mu_i=\operatorname{softplus}_\beta(\eta_i)$. On Wingert each 1\,s chunk is split into
five 200\,ms windows, treated as independent, and the sum runs over the ten 20\,ms
bins of a window (five from each of its two 100\,ms sub-chunks). For Cowley
we train for 40 epochs. The dependence parameters do not come from the readout: the
loadings $C$ ($K=3$) and private variances $\boldsymbol\psi$ are learned per session,
with the loadings initialised non-negative, and are held fixed for the first 2{,}000
steps while the mean trains. Samples of $v_i$ are drawn in Gaussian space, squared and
floored, yielding predictions of $\tilde{y_i}$. Note that for Wingert count mean results, instead of sampling we use the closed form, $\mathbb E[\tilde y_i]=\sum_{c\ge1}\Pr\bigl(v_i\ge\sqrt c\bigr)$.

\paragraph{Temporal FlowFA.}
Temporal FlowFA is trained with the same dequantised Gaussian likelihood,
now jointly over the $\tilde T=10$ bins of a 200\,ms window, with
$v_{i,\tilde t}=g_i(\tilde y_{i,\tilde t}+\upsilon_{i,\tilde t})$ and the spatiotemporal
covariance $\Sigma_{\mathrm{TFA}}$ of Appendix~\ref{app:model_comparison}:
\begin{align*}
\mathcal L_{\mathrm{TFA}}&=-\log\mathcal N\bigl(\operatorname{vec}\mathbf v;\,\operatorname{vec}\boldsymbol\mu,\,\Sigma_{\mathrm{TFA}}\bigr)-\sum_{i,\tilde t}\log g_i'(\tilde y_{i,\tilde t}+\upsilon_{i,\tilde t}),
\end{align*}
with each Softplus output mapped through the \textit{learned} marginal transform to the
Gaussian location of its bin,

\begin{align*}
\mu_{i,\tilde t}&=g_i\bigl(\operatorname{softplus}_\beta(\eta_{i,\tilde t})\bigr).
\end{align*}

Unlike in static FlowFA, the transform in Temporal FlowFA is a per-unit log with \textit{learned} affine parameters
\begin{equation*}
g_i(y)=a^{(2)}_i\sinh\!\Bigl(b_i\operatorname{asinh}\bigl(a^{(1)}_i\log y+t^{(1)}_i\bigr)-c_i\Bigr)+t^{(2)}_i,
\qquad a^{(1)}_i,a^{(2)}_i,b_i>0.
\end{equation*}
The parameters are initialised such that $g_i$ starts as $\log y$. Moreover, within the temporal covariance parameters, each factor's time course is spanned by a fixed $Q=3$ orthogonal-polynomial basis over the ten bins of a window, with a learned covariance $\Sigma_k=G_kG_k^\top$ (initialised to the identity).

\paragraph{Schmidt model.}
The Schmidt model (Appendix~\ref{app:model_comparison}) is trained
by maximising an evidence lower bound with an amortised posterior
$q_\phi(\mathbf z_{1:\tilde T}\mid\tilde{\mathbf Y},\mathbf m)$, i.e.\ by minimising
\begin{align*}
\mathcal L_{\mathrm{ELBO}}&=\frac{1}{N_s\tilde T}\Bigl(-\sum_{i,\tilde t}\log\operatorname{Poisson}\bigl(\tilde y_{i,\tilde t};\,\lambda_{i,\tilde t}\bigr)
+\beta_{\mathrm{KL}}\,\mathrm{KL}\bigl(q_\phi(\mathbf z_{1:\tilde T}\mid\tilde{\mathbf Y},\mathbf m)\,\big\|\,\mathcal N(0,I)\bigr)\Bigr),
\end{align*}
averaged over the batch, with $\mathbf z_{1:\tilde T}$ a single reparameterised sample from
$q_\phi$ and the Softplus outputs setting the stimulus-driven rate that the shared
state scales multiplicatively,

\begin{align*}
\lambda_{i,\tilde t}&=\operatorname{softplus}_\beta(\eta_{i,\tilde t})\,\exp\bigl(w_i^\top z_{\tilde t}\bigr).
\end{align*}

Here $\eta_{i,\tilde t}$ plays the role of the stimulus drive $f_{i,\tilde t}$ in
Appendix~\ref{app:model_comparison}, with $K=12$, one state per 20\,ms bin, and signed
per-session loadings $w_i$ initialised from $\mathcal N(0,0.1^2)$ and excluded from
weight decay. The posterior sits beside the readout rather than on it: a
session-specific linear map of the masked responses and their mask $\mathbf m$ feeds a
shared gated recurrent unit (GRU) that outputs a Gaussian over $\mathbf z_{1:\tilde T}$. A random fraction of
units, drawn uniformly between 25\% and 75\%, is observed in each training step, the
KL term is computed in closed form, and its weight $\beta_{\mathrm{KL}}$ is ramped from
0 to 1 over the first 2{,}000 steps. For Cowley we train for 60 epochs. At evaluation
the posterior is not used: samples draw $z_{\tilde t}$ from the prior and then Poisson
counts, and the closed-form mean is
$\mathbb E[\tilde y_{i,\tilde t}]=\operatorname{softplus}_\beta(\eta_{i,\tilde t})\exp(\|w_i\|^2/2)$.
Relative to \citet{schmidt2025dynamic}, the calcium observation model is replaced by a
Poisson law for spike counts and the state scales the rate multiplicatively rather
than entering before the nonlinearity; with $K=0$ the model reduces exactly to the
Poisson baseline.

\paragraph{Hyperparameter selection.}
Baseline hyperparameters were set during development on the visual sessions of one animal and then used for both datasets. For Temporal FlowFA, we compared $K\in\{0,3,8\}$ factors, a trial-wide ($Q=1$), polynomial ($Q=3$) or independent-per-bin temporal basis, and a fixed against a learned log transform, and kept $K=3$, $Q=3$ and the learned transform. For the Schmidt model, we compared $K\in\{0,3,12\}$, Bernoulli and Poisson observations, the loading initialization, and the KL weight. All models use the same schedule. The peak learning rate is instead chosen per model and dataset, SpikeDiT's included, as the best of a sweep by noise-corrected $R^2$, and is used for all of that model's metrics (Appendix~\ref{app:lr_sweep}, Table~\ref{tab:lr_sweep}). All models are evaluated at their final checkpoint.

\paragraph{Output bin width.}
All baselines are reported with 20\,ms output bins. We also trained each of them at 10, 5 and 1\,ms, at the learning rate selected at 20\,ms. At finer bins the Schmidt model's shared variability shrinks and Temporal FlowFA becomes less accurate, while the Poisson encoder changes little down to 5\,ms (Appendix~\ref{app:lr_sweep}, Table~\ref{tab:bin_width}).

\paragraph{Fine-grid emission for count baselines.}
As noted in Appendix~\ref{app:model_comparison}, each of the baselines emits response predictions on a coarser grid than the 1\,ms resolution of SpikeDiT. Accordingly, to compare the baselines on fine-grained metrics, we apply two different upsampling strategies for estimating within-bin timing. Under the first strategy, \textit{random}, given the spike count $c$ for a coarse bin of width $t_b$\,ms we place each of the $c$ spikes into one of the $t_b$ millisecond bins, sampled uniformly with replacement (so multiple spikes can share a slot). For the second, \textit{even}, we distribute the spikes evenly to bins with deterministic offsets, $\lfloor(k+\tfrac12)\,t_b/n\rfloor$, $k=0,\dots,n-1$. FlowFA is
excluded from fine-grid analyses, since with one count per 200\,ms window its spike
timing would be determined entirely by the placement rule.

\FloatBarrier
%separate hyperparams into model and training tables. shared and dataset sepecific separate tables. Also data params belong in its own table in the datasets portion of section H
\section{Training and sampling hyperparameters}
\label{app:hparams}
Table~\ref{tab:hparams} lists the configuration of the two primary
SpikeDiT models. The tokenizer and flow-transformer architecture is identical for both datasets, whereas
the stimulus encoder, readout details, projected-CRPS dose and training
schedule are dataset-specific.

\begin{table}[h!]
\caption{Hyperparameters of the primary models. Both use seed 42
and the terminal checkpoint.}
\label{tab:hparams}
\centering
\begingroup
\small
\renewcommand{\arraystretch}{1.1}
\begin{tabular}{@{}lll@{}}
\toprule
 & Cowley (visual) & Wingert (auditory) \\
\midrule
\multicolumn{3}{@{}l}{\emph{Data}} \\
Stimulus input & RGB image, $224\times224$ & 32-channel cochleagram, 100\,Hz \\
Response window & 0--200\,ms after onset & 1\,s segment + 1\,s preceding sound \\
Response bin & 1\,ms & 1\,ms \\
\midrule
\multicolumn{3}{@{}l}{\emph{Tokenizer (frozen, shared)}} \\
Token length / width & 100\,ms / $D=16$ & 100\,ms / $D=16$ \\
Tokens per unit per trial & $T_z=2$ & $T_z=10$ \\
Latent scale (train-calibrated) & 0.5037 & 0.4929 \\
\midrule
\multicolumn{3}{@{}l}{\emph{Stimulus encoder}} \\
Architecture & DINOv3 ViT-S/16 & Dilated conv.\ (rank 96, kernel 7, \\
 & & dilations 1/2/4/8) + 2 self-attn.\ layers \\
Initialisation & DINOv3 pretrained & None \\
Frozen steps & 1{,}000 (then all layers trained) & 0 (all layers trained) \\
Encoder warm-up steps & 500 (LR ramp after unfreezing) & -- (uses global warm-up) \\
Encoder LR multiplier & 0.1 & 3.0 \\
\midrule
\multicolumn{3}{@{}l}{\emph{Readout}} \\
Cross-attention heads / MLP ratio & 4 / 4 & 4 / 4 \\
Query / attention width (heads $\times$ head dim) & 192 ($4\times48$) & 384 ($4\times96$) \\
Readout-token self-attention & 1 block, 4 heads & none \\
Session / subject embedding & yes / yes & no / yes \\
Conditioning width & 120 & 120 \\
\midrule
\multicolumn{3}{@{}l}{\emph{Flow transformer}} \\
Blocks / hidden width / heads & 4 / 192 / 4 & 4 / 192 / 4 \\
MLP ratio / temporal conv.\ kernel & 4 / 3 & 4 / 3 \\
Flow-time distribution & logit-normal$(-1, 0.5)$ & logit-normal$(-1, 0.5)$ \\
Flow-time draws per example & 4 & 4 \\
\midrule
\multicolumn{3}{@{}l}{\emph{Projected CRPS}} \\
Dose $\alpha$ & 0.05 & 0.01 \\
Weights: count / spatial level / & 5.75e-3 / 3.5e-4 / & 1.15e-3 / 7.0e-5 / \\
\quad spatial contrast / temporal level / & 2.15e-2 / 3.7e-4 / & 4.3e-3 / 7.4e-5 / \\
\quad temporal contrast & 5.5e-2 & 1.1e-2 \\
Applied every / draws per bank & 4 batches / 8 & 4 batches / 4 \\
Training-time sampler & Euler, 5 steps & Euler, 5 steps \\
\midrule
\multicolumn{3}{@{}l}{\emph{Optimisation}} \\
Optimiser & AdamW, $\beta=(0.9, 0.999)$, wd 0.01 & AdamW, $\beta=(0.9, 0.999)$, wd 0.01 \\
Learning rate / schedule & $2\times10^{-3}$, cosine to $10^{-5}$ & $10^{-3}$, cosine to $10^{-5}$ \\
Warm-up & 1{,}000 steps & 1{,}200 steps \\
Batch & 64 images $\times$ 4 accum. & 8 sequences $\times$ 4 crops $\times$ 4 accum. \\
Training length & 50 epochs (76{,}700 steps) & 60{,}000 steps \\
Precision / gradient clipping & bf16 mixed / 1.0 & bf16 mixed / 1.0 \\
\midrule
\multicolumn{3}{@{}l}{\emph{Evaluation sampling}} \\
Sampler & Euler, 20 steps & Euler, 20 steps \\
Draws per presentation & 256 & 256 \\
\bottomrule
\end{tabular}
\endgroup
\end{table}

\clearpage
%%%%%%%%%%%%%%%%%%%%%%%
\FloatBarrier

\section{Monte-Carlo estimation and the choice of $K$.}
\label{app:k-convergence}
Our model is generative: for a given stimulus, each draw is one binary spike train on the 1\,ms grid, obtained by decoding a randomly generated token grid. A draw is not a firing rate or the parameter of a count distribution; firing rates are expectations under the model. As such, every quantity we compare with the recording is an expectation
under the model's conditional distribution. That distribution is defined only
implicitly, by the flow head and the tokenizer decoder, so none of these
expectations has a closed form. We estimate each by Monte-Carlo integration,
averaging over $K$ independent draws per stimulus presentation. The sampled
baselines are evaluated in the same way.

Finite $K$ adds sampling noise to the estimates, and that noise lowers
correlation-based scores. A noisy estimate of the mean, for instance,
correlates less well with the recording than the true mean does. The reported
scores are therefore conservative, and they rise towards their limit as $K$
grows. The Poisson baseline provides a check, because its conditional mean is
known in closed form and so gives the exact $K \to \infty$ value.

\begin{figure}
\includegraphics[width=0.99\linewidth]{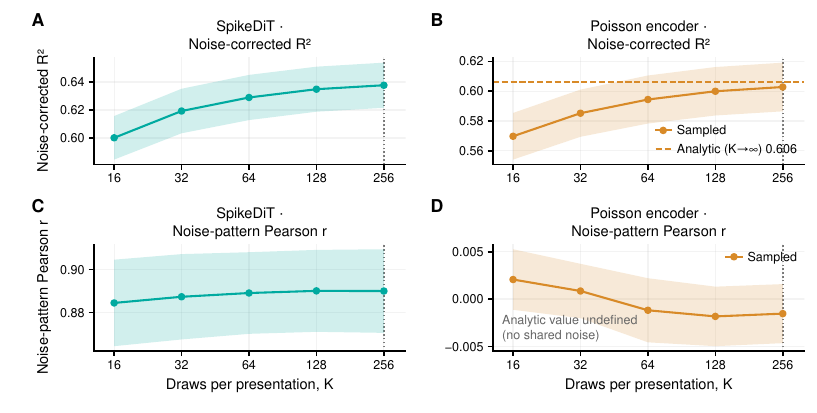}

\caption{\textbf{Monte-Carlo convergence of mean prediction and noise-pattern agreement.} Noise-corrected $R^2$ (A, B) and noise-pattern Pearson $r$ (C, D) for SpikeDiT (A, C) and the Poisson encoder (B, D). Lines show session means and bands $\pm1$ s.e.m.
Results are shown for the macaque visual cortex recordings \citep{cowley2026compact}.
}
\label{fig:app-k-convergence-1}
\end{figure}

\begin{figure}
\includegraphics[width=0.99\linewidth]{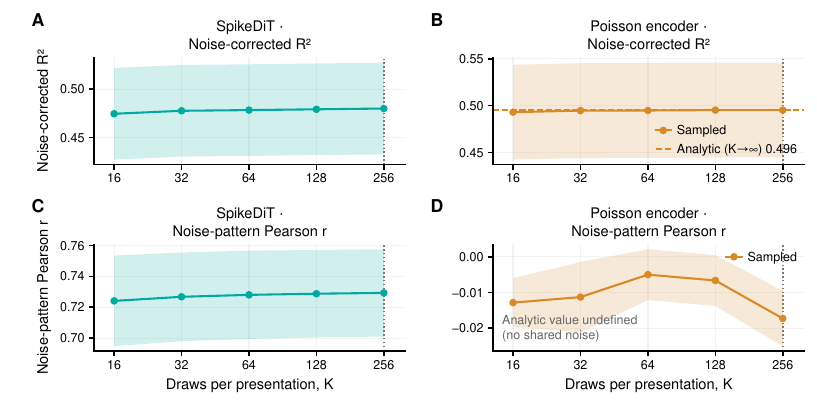}

\caption{\textbf{Monte-Carlo convergence of mean prediction and noise-pattern agreement.} Noise-corrected $R^2$ (A, B) and noise-pattern Pearson $r$ (C, D) for SpikeDiT (A, C) and the Poisson encoder (B, D). Lines show session means and bands $\pm1$ s.e.m.
Here shown for the ferret auditory cortex dataset \citep{wingert2026auditory}.
}
\label{fig:app-k-convergence-2}
\end{figure}

Figures ~\ref{fig:app-k-convergence-1} and ~\ref{fig:app-k-convergence-2} score both our model and the Poisson baseline at
$K = 16, 32, \dots, 256$, on both datasets. The noise-corrected $r^2$ saturates.
On Cowley its gap to Poisson's exact limit roughly halves with each doubling of
$K$, as expected for a bias that decays as $1/K$, and at $K = 256$ it is 0.0034,
under a quarter of a session SEM. For SpikeDiT, the last doubling (128 to 256) adds
0.003. On Wingert the curves are flat by $K = 128$: Poisson ends within
$4 \times 10^{-4}$ of its limit, and SpikeDiT rises by only 0.005 over the whole range and
by less than 0.001 from $K = 128$ to $K = 256$. Wingert's one-second counting windows hold many more spikes, which
is consistent with this faster convergence. The noise-pattern correlation barely
depends on $K$ on either dataset: SpikeDiT moves from 0.885 to 0.890 on Cowley and
is flat from $K = 32$ on Wingert. For SpikeDiT, changes from $K = 128$ to $K = 256$ in the displayed scores are below 0.18 session SEM on both datasets. We therefore use
$K = 256$ for all mean-prediction and variability scores.

\FloatBarrier
%%%%%%%%%%%%%%%%%%%%%%%
\section{Spike tokenizer}
\label{app:tokenizer}

The Conv-VAE is the single-neuron convolutional tokenizer described in a
concurrent study \citep{anonymous2026tokenizers}. The shared tokenizer was pretrained on spikes alone, across species and brain regions. Both target datasets were excluded, and its architecture and hyperparameters were fixed before reconstruction on either was evaluated. We use its \textit{frozen} encoder
to map each neuron's binary spiking activity in a 200\,ms window,
$y\in\{0,1\}^{200}$ at 1\,ms resolution, to two tokens, one per non-overlapping
100\,ms, $u\in\mathbb{R}^{D\times2}$ with $D=16$. These continuous tokens serve as
the prediction target for SpikeDiT and are passed to the \textit{frozen} decoder to
reconstruct spikes. The encoder consists of a patchification stage followed by
three stages of residual blocks, the first two of which downsample time by a factor
of two; the decoder mirrors this with two upsampling stages and a final
de-patchification (Table~\ref{tab:tokenizer_arch}). Note that the encoder downsampling convolution strides equal their kernel size (all other convolutions are $1 \times 1$) so each token depends only on
its own 100\,ms. The decoder's upsampling kernels cross the token boundary, using temporal information from both windows. No cross-neuron information is used for either.

The output of the decoder's de-patchification is passed through a
sigmoid, giving per-bin Bernoulli spike probabilities $\hat p\in[0,1]^{200}$, and
the tokenizer is trained with a binary cross-entropy objective against the recorded
spikes. During this \textit{tokenizer pre-training}, the latent space is
parameterized as a per-token diagonal Gaussian,
\begin{equation}
q_\phi(u\mid y)=\mathcal{N}\!\left(
\mu_\phi(y),\operatorname{diag}\bigl(\sigma_\phi^2(y)\bigr)\right),
\label{eq:tokenizer_posterior}
\end{equation}
regularized towards a standard normal prior by a KL term. For tokenizer
inference (i.e., the tokenization step of SpikeDiT) we use only the mean,
$\mu_\phi(y)$. We also use the SIGReg regularizer \citep{balestriero2025lejepa}, which
encourages an isotropic Gaussian distribution of the latent samples, pooled over
units, time steps and windows. The full objective is
\begin{equation}
\begin{split}
\mathcal L_{\mathrm{tok}}
&=-\bigl\langle y_t\log\hat p_t+(1-y_t)\log(1-\hat p_t)\bigr\rangle_t\\
&\quad+\gamma_{\mathrm{KL}}\,\mathrm{KL}\bigl(q_\phi(u\mid y)\,\big\|\,\mathcal N(0,I)\bigr)
+\gamma_{\mathrm{SIG}}\,\mathrm{SIGReg}(u),
\qquad u\sim q_\phi(u\mid y),
\end{split}
\label{eq:tokenizer_objective}
\end{equation}
where $\hat p=\operatorname{sigmoid}(\mathrm{Dec}(u))$,
$\gamma_{\mathrm{KL}}=10^{-6}$ (cyclically annealed over training) and
$\gamma_{\mathrm{SIG}}=10^{-3}$.

The tokenizer was trained on the ``Full'' corpus assembled in
\citet{anonymous2026tokenizers} (see Appendix~\ref{app:anon-tokenizers}), which contains nearly 20 billion sorted spikes from
public as well as unreleased datasets. We also inherit that study's data splits,
which hold out the Cowley and Wingert datasets entirely as part of the
\textit{xSrc} evaluation tier, so neither encoding dataset used here was seen during
tokenizer pre-training. See Table~\ref{tab:tokenizer_training} for training
settings.

For the SpikeDiT flow targets, we additionally divide the tokenizer
latents by a constant $s$, an empirical estimate of the standard deviation of the
tokens over each dataset's training split (Table~\ref{tab:hparams}), so that the
prediction targets have approximately unit variance. Generated latents are
multiplied by $s$ before decoding. For SpikeDiT sampling, spikes are emitted by
thresholding the decoded probabilities at 0.5 rather than by Bernoulli sampling, so
all trial-to-trial variability comes from sampling new latents with the stimulus-conditioned flow.

\begin{table}[h!]
\caption{Conv-VAE architecture. Output
shape is channels $\times$ time steps; all convolutions have kernel 1 across units.
Res.\ block: [RMSNorm, SiLU, $1\times1$ conv]$\times2$ with residual connection.}
\label{tab:tokenizer_arch}
\centering
\begingroup
\small
\begin{tabular}{@{}lll@{}}
\toprule
Stage & Operator & Output \\
\midrule
\multicolumn{3}{@{}l}{\emph{Encoder}} \\
input & binary spikes $y$, 1\,ms & $1\times200$ \\
patchify & 25\,ms patches & $25\times8$ \\
stem & $1\times1$ conv, 64 & $64\times8$ \\
stage 1 & res.\ block, 64 $\times2$; conv $k{=}2$, stride 2 & $64\times4$ \\
stage 2 & res.\ block, 128 $\times2$; conv $k{=}2$, stride 2 & $128\times2$ \\
stage 3 & res.\ block, 256 $\times2$ & $256\times2$ \\
middle & res.\ block, 256 $\times2$ & $256\times2$ \\
head & RMSNorm, SiLU, $1\times1$ conv, $2D$; $1\times1$ conv, $2D$ & $\mu_\phi,\log\sigma_\phi^2$: $D\times2$ each \\
\midrule
\multicolumn{3}{@{}l}{\emph{Decoder}} \\
stem & $1\times1$ conv, $D$; $1\times1$ conv, 64 & $64\times2$ \\
middle & res.\ block, 64 $\times2$ & $64\times2$ \\
stage 1 & res.\ block, 64 $\times2$; $2\times$ upsample, conv $k{=}2$ & $64\times4$ \\
stage 2 & res.\ block, 64 $\times2$; $2\times$ upsample, conv $k{=}2$ & $64\times8$ \\
stage 3 & res.\ block, 32 $\times2$ & $32\times8$ \\
head & RMSNorm, SiLU, $1\times1$ conv, 25; unpatchify & $1\times200$ logits \\
output & sigmoid & $\hat p\in[0,1]^{200}$ \\
\midrule
\multicolumn{3}{@{}l}{Parameters: 782{,}303} \\
\bottomrule
\end{tabular}
\endgroup
\end{table}

\begin{table}[h!]
\caption{Conv-VAE training settings.}
\label{tab:tokenizer_training}
\centering
\begingroup
\small
\begin{tabular}{@{}ll@{}}
\toprule
Training data & training split of \citet{anonymous2026tokenizers}; C4, Cowley, Wingert held out \\
Training window & 1\,s at 1\,ms resolution \\
Batch size & 512 windows \\
Training length & 62{,}500 steps (7.98 epochs); final checkpoint \\
Optimizer & AdamW, betas $(0.95,\,0.999)$, weight decay 0 \\
Learning rate & $7\times10^{-4}$; 100 warm-up steps, cosine decay over 8 epochs to $10^{-5}\times$ peak \\
Reconstruction loss & binary cross-entropy, mean over bins \\
KL weight $\gamma_{\mathrm{KL}}$ & cyclical linear annealing, $0\to10^{-6}$, 4 cycles \\
SIGReg weight $\gamma_{\mathrm{SIG}}$ & $10^{-3}$; 256 random projections, 17 knots on $[0,3]$ \\
Latent width $D$ & 16 per 100\,ms token \\
Seed & 42 \\
\bottomrule
\end{tabular}
\endgroup
\end{table}

\FloatBarrier
\section{Flow training and sampling}
\label{app:flow_training}

This appendix specifies the flow-matching target and loss, the projected CRPS term, and the samplers used for the reported models.
See Table~\ref{tab:hparams} for numerical settings and hyperparameters.

\paragraph{Flow matching.}
We train the flow matching model on the tokenizer's posterior means for each recorded trial. Before training, we standardize the tokens by the global standard deviation of the latents using initial training minibatches, and rescale during inference.
The starting distribution in flow matching is set to the standard Normal $\epsilon\sim\mathcal{N}(0,I)$, with straight paths $Z_\tau=(1-\tau)\epsilon+\tau Z_1$ as trajectories during training, as introduced in Rectified Flow Matching \citep{liuFlowStraightFast2022, lipman2023flow}.
We use the mean squared error between the learned velocity field $v_\theta(Z_\tau,\tau,c(x,s))$ and $Z_1-\epsilon$ as the training objective.
During training, we sample the flow times from a Logit Normal distribution $\tau=\operatorname{sigmoid}(-1+0.5\,\xi)$ with $\xi\sim\mathcal{N}(0,1)$.
The parameters of this distribution deviate from the typical Logit Normal parameters used for flow matching elsewhere, and place 90\% of the mass in the time range $[0.14,0.46]$.
For both datasets, we draw four pairs $(\tau,\epsilon)$ per example.
We use no conditioning dropout or time-dependent loss weighting.%---in fact, we empirically saw worsened inference-time behavior with conditioning dropout and classifier-free guidance.

\paragraph{Projected CRPS estimator.}
To compute the Projected CRPS loss term (Section~\ref{sec:crps}), we generate two independent banks of $K$ trials per example, $\widehat{\mathbf{A}}^{(1:K)}$ and $\widehat{\mathbf{B}}^{(1:K)}$. We then score each projection $a$ against the recorded trial $\mathbf{Y}$:
\begin{equation}
\begin{split}
\widehat{\mathrm{CRPS}}_a
={}&\frac{1}{2K}\sum_{k=1}^{K}\left(
\bigl|a^\top\widehat{\mathbf{A}}^{(k)}-a^\top\mathbf{Y}\bigr|
+\bigl|a^\top\widehat{\mathbf{B}}^{(k)}-a^\top\mathbf{Y}\bigr|\right)\\
&-\frac{1}{2K^2}\sum_{k,\ell=1}^{K}
\bigl|a^\top\widehat{\mathbf{A}}^{(k)}-a^\top\widehat{\mathbf{B}}^{(\ell)}\bigr|.
\end{split}
\label{eq:projected_crps}
\end{equation}
The first term uses all $2K$ draws, and the second compares draws only across the banks, requiring only independent pairs.

% \paragraph{CRPS projections.}
We score each unit's window count, together with fixed projections of the window-count vector and of counts binned at 20 and 50\,ms (for Cowley) or 20 and 200\,ms (for Wingert).
We draw these projections once using a fixed random seed, and they depend only on the number of units and bins.
For level projections, we use statistics such as population sums and sums of unit pairs.
For contrast projections, we enforce the projections to sum to zero across (1) units for window counts, and (2) time within each unit for binned counts.
For each projection, we normalize it to unit length and divide it by $\max\{10^{-2},(\sum_j a_j^2\mu_j)^{1/2}\}$.
This rescaling ensures unit standard deviation under independent Poisson counts at the training means $\mu_j$.
For the Wingert dataset, the chunks are not stimulus-locked, and therefore $\mu_j$ is averaged over bins within a unit.

% \paragraph{CRPS loss term weights.}
The full CRPS objective is written as a weighted sum of losses on the various projections over different statistics: 
\begin{equation}
\mathcal{L}_{\mathrm{FM}}+\alpha\left(
w_{\mathrm{count}}\mathcal{L}_{\mathrm{count}}
+w_{\mathrm{space}}^{\mathrm{lev}}\mathcal{L}_{\mathrm{space}}^{\mathrm{lev}}
+w_{\mathrm{space}}^{\mathrm{con}}\mathcal{L}_{\mathrm{space}}^{\mathrm{con}}
+w_{\mathrm{time}}^{\mathrm{lev}}\mathcal{L}_{\mathrm{time}}^{\mathrm{lev}}
+w_{\mathrm{time}}^{\mathrm{con}}\mathcal{L}_{\mathrm{time}}^{\mathrm{con}}
\right).
\label{eq:crps_objective_full}
\end{equation}
The reference weights are set as $(w_{\mathrm{count}},w_{\mathrm{space}}^{\mathrm{lev}},w_{\mathrm{space}}^{\mathrm{con}},w_{\mathrm{time}}^{\mathrm{lev}},w_{\mathrm{time}}^{\mathrm{con}})=(0.115,0.007,0.43,0.0074,1.1)$. These weights were tuned on the Cowley dataset's training split, by comparing gradient norms using the flow network's checkpoint.
The reported models scale these weights by $\alpha=0.05$ on Cowley and $0.01$ on Wingert, see Table~\ref{tab:hparams} for details.

% \paragraph{Gradients through generation.}
We compute the CRPS loss term once per optimizer step, using only one of the four accumulated micro-batches.
On Cowley, this amounts to using 8 images with 2 banks of 8 trials generated from the model, and on Wingert, 2 chunks with 2 banks of 4 generated trials.
To generate these trials during training, we use a five-step Euler sampler and backpropagate through it to compute the CRPS loss' gradients.
This incorporates the gradients propagated through the tokenizer's decoder itself.
Since the decoder thresholds the logits to yield the spike trains, we use a straight-through estimator to approximate the gradients \citep{bengio2013estimating}.
While this surrogate gradient estimator is biased, we found it to empirically work well.
On an earlier Cowley checkpoint, where 1.6\% of decoder outputs exceeded $1/2$, the variance of the soft window count across generated trials matched that of the emitted count (with Pearson $r=0.993$--$0.998$ and ratio 0.99--1.02).

\paragraph{Sampling.}
During evaluation, we integrate the learned field from $Z_0\sim\mathcal{N}(0,I)$ with 20 uniform Euler steps and decode into spikes 200\,ms window (two tokens) at a time.
A Wingert chunk is decoded as five such windows and concatenated.
As mentioned before, the decoder outputs binary spikes $\{0,1\}$ at each unit and millisecond by thresholding the logit outputs, and consequently, the flow generates trial-to-trial variability by transforming independent draws of $Z_0$.
We use $K=256$ draws for each stimulus presentation to score mean prediction and variability (see Appendix~\ref{app:k-convergence}).

\section{Inference-time completion}
\label{app:conditional_sampling}

In this appendix, we describe how we complete partially observed responses with the trained model, and how we evaluate these completions (Figure~\ref{fig:dose_and_time}).
We condition the generation on observed activity without retraining the vector field by using the Flower solver \citep{pouryaFlowerFlowMatchingSolver2025}.
All completion experiments are evaluated on the Cowley dataset.

\paragraph{Observations.}
We consider two kinds of partial observations--- completion from other neurons, and completion in time.
For completion from other neurons, we split each session's units into observed and hidden halves, and score the hidden half by revealing 5, 10, 20, or 50\% of the population as subsets of the observed half.
We use the same subsets for every trial.
For completion in time, we reveal the first token of every unit, i.e.\ the first 100\,ms, and score the second 100\,ms.
We represent the observation in both cases as a boolean mask $M$ on the token grid.
To obtain the observed tokens $Z^{\mathrm{obs}}$, we (1) set the unobserved spikes to zero, (2) encode the response with the frozen tokenizer, and (3) set the unobserved tokens to zero again.
While the tokens are per-unit and constitute 100\,ms windows, the tokenizer is not expected to interfere in this evaluation.
However, in order to factor out its effect, we still perform this step.
This ensures that $Z^{\mathrm{obs}}$ depends only on the observed spikes.
Since the tokenizer never mixes units and its encoder tokens do not overlap
in time (Appendix~\ref{app:tokenizer}), this masking is equivalent to encoding only the
observed units or, for completion in time, only the first 100\,ms.

\paragraph{Solver.}
Starting from noise $Z_0\sim\mathcal{N}(0,I)$, we use the same 20-step Euler-sampled uniform grid as for standard sampling, and at each step from $\tau$ to $\tau'$ compute
\begin{equation}
\begin{split}
\hat Z_1&=Z_\tau+(1-\tau)\,v_\theta(Z_\tau,\tau,c),~\text{then}\\
Z^{\star}&=M\odot Z^{\mathrm{obs}}
  +(1-M)\odot\bigl(\hat Z_1+\sigma_r(\tau)\,\xi\bigr),~\text{combined into}\\
Z_{\tau'}&=\tau'\,Z^{\star}+(1-\tau')\,\epsilon,
\end{split}
\label{eq:flower_step}
\end{equation}
with $\sigma_r(\tau)=(1-\tau)/\sqrt{\tau^2+(1-\tau)^2}$ and fresh $\xi,\epsilon\sim\mathcal{N}(0,I)$ at every step.
In a nutshell, each step first predicts the clean endpoint $\hat Z_1$ from the current state, then replaces the observed tokens with their recorded values and perturbs the hidden ones, and finally re-noises the result to the next flow time.
For the last step, we simply return $Z^\star$ and decode into spikes  (Appendix~\ref{app:flow_training}).
With noiseless observations, this is what Flower's measurement step reduces to.
Reusing the noise implied by the current state, $(Z_\tau-\tau\hat Z_1)/(1-\tau)$, instead of drawing a fresh $\epsilon$ would reduce the update to clamped Euler inpainting.
We never copy recorded spikes into the output; instead, we exclude the observed units and the revealed first 100\,ms from scoring.

% \paragraph{Controls.}
We compare each completion against two controls that use the same solver.
In the no-observation control, the mask is empty reducing the solver to unconditional sampling, and yielding the 0\% point of each curve in Figure~\ref{fig:dose_and_time}A and the baseline in Figure~\ref{fig:dose_and_time}B.
In the mismatched control, we reveal the same units, but take their activity from a different presentation of the same image.
The mismatched control provides the same stimulus information as the matched completion, but without trial-specific fluctuations.
Therefore, any gain beyond it comes from shared trial-to-trial variability.
All completions share the initial noise and every subsequent noise draw, ensuring that the differences between them arise from the observation itself.

\paragraph{Evaluation.}
We use the validation images of all 37 visual cortex sessions, up to 100 images per session that were presented at least twice.
For each image, we score one presentation and, for the mismatched control, another provides the context, giving 3,660 trials in total.
We generate $K=32$ completions per trial.
For each hidden unit, we then compute the Pearson correlation across trials (averaged over units) between the mean count over completions and the count recorded on the same trial.
We compute 95\% paired bootstrap confidence intervals over all sessions using 2,000 resamples.
Since averaging a finite number of completions attenuates the correlation, its absolute value increases with $K$, and we therefore compare all arms at the same $K$.
When comparing a session's gain to its baseline, we estimate the two on disjoint halves of its trials, since estimating both on the same trials biases their covariance by $-\mathrm{Var}(\text{baseline})$.

\paragraph{Latent-variable baselines.}
We ran the same experiment on Temporal FlowFA and the Schmidt model, on the same trials, hidden units, revealed subsets and controls, scored in the same way with $K=32$. Each frozen baseline is conditioned on the revealed counts through the posterior of its shared latent state, which we approximate by importance sampling and check against independent samplers. For each trial, we draw 32 latent states from this posterior and sample the hidden neurons' counts given each. The baselines receive the revealed counts in their native 20\,ms bins, and SpikeDiT the revealed spikes on its 1\,ms grid.
SpikeDiT's completions are the most accurate at every revealed fraction and in time (Table~\ref{tab:completion_baselines}). Temporal FlowFA starts from a lower no-context accuracy and gains less from the revealed neurons ($+0.080$ at 50\%, against $+0.097$ for SpikeDiT), and the Schmidt model gains least ($+0.047$) and nothing from the first 100\,ms, because its shared state is drawn independently in every 20\,ms bin. As for SpikeDiT, revealing neurons from a different repeat produces no gain for either baseline.

\begin{table}[h]
\centering
\caption{Completion accuracy of SpikeDiT and the latent-variable baselines: single-trial count correlation of the scored units, mean over 37 sessions (Temporal FlowFA: 31). Columns give the fraction of the population revealed from the same trial, or 50\% revealed from a different repeat, and completion in time (100--200\,ms) without context or with the first 100\,ms revealed. 95\% paired bootstrap intervals are at most $\pm0.04$.}
\label{tab:completion_baselines}
\small
\begin{adjustbox}{max width=\textwidth}
\begin{tabular}{lcccccccc}
\toprule
& \multicolumn{6}{c}{Revealed neurons} & \multicolumn{2}{c}{Completion in time} \\
\cmidrule(lr){2-7}\cmidrule(lr){8-9}
Model & 0\% & 5\% & 10\% & 20\% & 50\% & 50\%, other repeat & None & First 100\,ms \\
\midrule
SpikeDiT & 0.310 & 0.334 & 0.349 & 0.373 & 0.407 & 0.288 & 0.253 & 0.303 \\
Temporal FlowFA & 0.270 & 0.297 & 0.311 & 0.329 & 0.350 & 0.252 & 0.207 & 0.253 \\
Schmidt model & 0.306 & 0.319 & 0.326 & 0.338 & 0.353 & 0.300 & 0.249 & 0.249 \\
\bottomrule
\end{tabular}
\end{adjustbox}
\end{table}

\section{Data details}
\label{app:recipe}
% \drafttodo{Provide one config/recipe table per dataset covering tokenizer
% version and pretraining exposure; latent shape and scaling; backbone/readout
% and attention; FM path and loss; CRPS projections and weights; optimization,
% regularization, examples/crops seen, checkpoint selection, seed, solver,
% hardware, and runtime. List differences in warm-start and scratch exposure.}

% \aigenerated{The Cowley comparison includes Poisson20, Schmidt20, temporalFA20,
% static FA, vanilla attention flow, and attention flow with CRPS dose 0.05,
% using subject embeddings and no primary training-unit filter. The Wingert
% comparison uses CRPS dose 0.01 and corresponding matched count and latent-factor
% baselines. A separate FM-only Cowley ablation uses a development-derived SNR
% threshold above 0.15.}
% \drafttodo{Add the final per-model manifest, exact Schmidt K12 Wingert comparison,
% training exposure, checkpoint-selection access, and seed identifiers.}

% =====================================================================
% LATEST SNIPPET 2 of 2: Appendix H (Dataset, architecture, and training
% details), datasets table. Insert in the datasets portion of Appendix H.
% =====================================================================

\paragraph{Datasets and evaluation supports.}
We use visual-cortex recordings from
\citet{cowley2026compact} and the auditory-cortex recordings of
\citet{wingert2026auditory}.
Table~\ref{tab:datasets} distinguishes the training cohorts from the
supports used for the main-figure evaluations. Cohort sizes count
recorded units separately across sessions.

\begin{table}[t]
\caption{Datasets and evaluation supports.
The response representation row describes the flow model; baseline
count grids are specified separately in the model details.}
\label{tab:datasets}
\centering
\small
\renewcommand{\arraystretch}{1.15}
\begin{tabular}{@{}p{0.23\textwidth}p{0.34\textwidth}p{0.37\textwidth}@{}}
\toprule
 & Cowley (visual) & Wingert (auditory) \\
\midrule
Species / recording areas
 & macaque, V4
 & ferret, primarily A1 and PEG; additional labels retained \\

Animal identities
 & Pepe (PE), Raul (RA), Wakko (WE)
 & CLT, LMD, PRN, SLJ \\

Training cohort
 & 37 sessions
 & 67 sessions after duplicate removal \\

Sessions per animal
 & PE: 19; RA: 12; WE: 6
 & CLT: 21; LMD: 9; PRN: 33; SLJ: 4 \\

Units per session
 & 95--96
 & 3--248 (median 40) \\

Units total
 & 3{,}550
 & 3{,}259 \\

Stimuli
 & static images, including natural and manipulated images
 & natural-sound sequences \\

Encoder input
 & RGB image, $224\times224$
 & 32-channel cochleagram, 100\,Hz \\

Stimulus context
 & current image
 & current 1\,s segment and preceding 1\,s of audio \\

Scored response window
 & 0--200\,ms after image onset
 & current 1\,s segment \\

Flow response representation
 & 1\,ms bins, binary
 & 1\,ms bins, binary \\

Downstream split
 & image identities within each session, approximately 70/15/15\%
 & within-session epoch partitions, with repeated test sequences
   excluded from training and validation \\

Main-figure evaluation support
 & test images from 37 sessions
 & test presentations from all sessions (excluding 11 ``donor'' sessions) \\

% Variability-analysis support
%  & 23 validation sessions, 2{,}206 units
%  & 11 donor sessions, 568 units \\

Repeat eligibility / layout
 & $\geq$30 validation images with $\geq$6 presentations per image
 & 6 sequences $\times$ 16 scored segments per session;
   10--35 presentations per sequence \\

\bottomrule
\end{tabular}
\end{table}

\paragraph{Recordings, cohort construction, and unit inclusion.}
\cite{cowley2026compact} recordings were obtained from macaque V4 using
chronically implanted Utah arrays. We use the spike sorting of
the original study. Of the 50 exported sessions, 44 carry the original
authors' training-session designation. Seven of these lack the embedded
image data required by our loader, leaving the 37-session cohort in
Table~\ref{tab:datasets}. Our primary comparisons retain all 3{,}550
exported units without an additional firing-rate or SNR
screen.

\citet{wingert2026auditory} recordings were obtained from awake, passively
listening ferrets using silicon electrode arrays and Neuropixels probes.
The original study describes Kilosort2 spike sorting followed by manual
curation. The processed export contains 68 files; we remove
\texttt{SLJ032a-B}, a duplicate recording export of
\texttt{SLJ032a}, leaving 67 sessions and 3{,}259 units. We retain the
exported units without an additional anatomical filter. Their retained
area labels comprise 2{,}128 A1, 699 PEG, 217 AC, 37 HC, and 178 unknown
labels. As such, the full training cohort is broader than an A1/PEG-only
population. The donor-panel eligibility rules described below are
evaluation-support restrictions, not training-cohort restrictions.

\paragraph{Downstream splits and repeated presentations.}
On data from \citet{cowley2026compact}, within each retained session, the author-supplied
image masks partition image identities into approximately
70/15/15\% training, validation, and test sets. All presentations of
an image belong to the same partition. Image IDs are session-local,
so split disjointness is checked within each session. The retained
cohort contains 393{,}407 training, 84{,}222 validation, and 84{,}301
test presentations.

Wingert's original partitions are intervals within each
recording, and the same recording sessions contribute training,
validation, and test epochs. We apply two stimulus-level safeguards
in addition to duplicate removal. First, the six canonical repeated
test sequences are removed from training and validation wherever
they occur. Second, ordinary validation is distinguished from
\texttt{valid\_novel}, which retains only sound identities absent
from every session's post-exclusion training set. This distinction
accounts for the stimulus encoder being shared across sessions:
a sound held out within one session may otherwise have appeared in
another session's training data.

The six canonical repeated sequences are
\texttt{STIM\_00seq1.wav}, \texttt{STIM\_00seq2.wav},
\texttt{STIM\_00seq3.wav}, \texttt{STIM\_00seq4.wav},
\texttt{STIM\_00seq5\_hand.wav}, and
\texttt{STIM\_00seq6\_hand.wav}.
Each presentation contains approximately 17.82\,s of active sound.
We extract 17 complete, nonoverlapping 1\,s response segments.
Primary evaluation excludes the onset segment, retaining segments
1--16, or $[1,17)$\,s relative to sound onset; the remaining fractional
tail is not scored. Each prediction receives the current audio segment
and its preceding 1\,s of audio, while only the current response segment
enters the loss or metric. Context is restricted to the same
presentation. The six sequences therefore define 96 scored stimulus
conditions per session. Segments from one presentation are parts of
the same experimental trial and are not counted as independent
experimental repeats.

\paragraph{Wingert development ``donor'' panel and test access.}
Because Wingert's repeated sequences are concentrated in
the original test partition, we designated a development set for
repeat-based evaluation of all models during development. Eleven sessions were designated as
donors using a heuristic combining animal/area stratification and
canonical-sequence repeat counts. The general
eligibility pool required at least ten presentations of each canonical
sequence and a session-mean firing rate of at least 5\,Hz.

The resulting sessions were
\texttt{CLT028c}, \texttt{CLT045d}, \texttt{CLT047c},
\texttt{CLT049c}, \texttt{LMD019a}, \texttt{LMD048a},
\texttt{LMD052a}, \texttt{PRN007a}, \texttt{PRN018a},
\texttt{PRN075a}, and \texttt{SLJ012a}.
They contain 568 units and 10--35 presentations per canonical sequence.
These are excluded from the final test set.

% \drafttodo{Resolve the intended ``full-dataset 1\,s test evaluation.''
% Available records describe a 40-session evaluation outside the donor
% panel and a separate 56-session comparison with the original Wingert
% model; neither establishes evaluation on all 67 sessions. For each
% test result included in the paper, specify the exact session and unit
% support, stimulus identities, segment grid, evaluated checkpoints,
% sampling settings, metrics, and prior access. Reconcile the earlier
% 56-session comparison with the later confirmation ledger before
% describing any support as previously untouched.}

\paragraph{Tokenizer data exposure}
% \aigenerated{We distinguish parameter fitting, checkpoint selection,
% and selection of the overall modeling recipe. The primary flow
% results use the terminal checkpoints specified in Appendix~C.
% Using terminal checkpoints does not by itself imply that architecture,
% training duration, auxiliary-loss strength, or other recipe choices
% were fixed without validation access. Wingert's ordinary validation,
% globally novel validation sounds, and donor-repeat development panel
% are distinct sources of development information and must be identified
% separately when describing those choices.}
Both datasets use the same frozen neural tokenizer. 
Its training configuration excludes Cowley
and Wingert from gradient-based tokenizer training. 
Both datasets are however present in the tokenizer's test data mixture, used
in some final evaluations in \citet{anonymous2026tokenizers}.

\section{Metric definitions}
\label{app:metrics}

\paragraph{Notation.}
A \emph{stimulus} $s$ is one image (Cowley) or one 1-s chunk of one of the six
repeated test sequences (Wingert; Table~\ref{tab:metrics-contrast}). For
unit $u$, $y_{sru}$ is the recorded spike count on repeat $r = 1,\dots,m_s$ in
the counting window. For mean-prediction and variability metrics, every model is sampled $K = 256$ times \emph{per
presentation}, so stimulus $s$ has $K m_s$ generated counts $\hat y_{sku}$: all
$K$ draws of every repeat, none reused across repeats.

\begin{table}[h]
\centering
\footnotesize
\begin{tabular}{@{}lll@{}}
\hline
 & Cowley (visual) & Wingert (auditory) \\
\hline
stimulus & image & 1-s chunk 1--16 of a sequence \\
count window & 0--200\,ms & whole 1-s chunk \\
PSTH grid & $10\times 20$\,ms & $50\times 20$\,ms \\
mean metrics & images, $\ge 2$ repeats & 96 stimuli, $\ge 6$ repeats \\
noise metrics & images, $\ge 6$ repeats & 96 stimuli, $\ge 6$ repeats \\
\hline
\end{tabular}
\caption{Where the two datasets differ. Everything else is identical.}
\label{tab:metrics-contrast}
\end{table}

\paragraph{Conditional-mean metrics.}
The predicted mean $\hat\mu_{su}$ is the average of all $K m_s$ draws, except
for the Wingert baselines, which use their closed-form conditional mean and so
carry no Monte-Carlo error in these metrics; in Table~\ref{tab:app-timing-glm}, Poisson (1\,ms) and its GLMs average their draws on both datasets. Covariance and Fano metrics are
computed from draws for every model on both datasets. \emph{Rate $r$} is the Pearson correlation, across
stimuli, of $\hat\mu_{su}$ with the repeat mean $\bar y_{su}$ of window counts.
\emph{PSTH $r$} correlates the repeat-mean PSTHs, smoothed by a Gaussian with
$\sigma = 20$\,ms truncated at $\pm 4\sigma$ (zero padding on Cowley, reflecting
padding on Wingert), over all (stimulus, bin) entries at once. The
\emph{noise-corrected $r^2$} is the unbiased estimator of
\citet{pospisil2021}. With $a_s = \hat\mu_{su} - \langle\hat\mu_{u}\rangle$ and
$b_s = \bar y_{su} - \langle\bar y_{u}\rangle$ centred over the $S$ stimuli,
\begin{equation}
r^2_{\mathrm{ER}} =
\frac{\bigl(\sum_s a_s b_s\bigr)^2 - \frac{\sigma^2}{n}\sum_s a_s^2}
     {\sum_s a_s^2\,\bigl(\sum_s b_s^2 - (S-1)\frac{\sigma^2}{n}\bigr)},
\label{eq:metrics-ncr2}
\end{equation}
where $\sigma^2$ is the mean over stimuli of the within-stimulus variance
($\mathrm{ddof}=1$) and $n$ the median repeat count. Units whose noise-corrected
signal variance $\sum_s b_s^2 - (S-1)\sigma^2/n$ is below 5\% of $\sum_s b_s^2$
are undefined and excluded, as are units with a constant prediction.

\paragraph{Noise covariance and correlation.}
Each stimulus gets its own covariance, about its own mean, and the matrices are
averaged with equal weight per stimulus:
\begin{equation}
\Sigma = \frac{1}{S}\sum_{s=1}^{S}
\frac{1}{n_s - 1}\sum_{j=1}^{n_s}
(\mathbf{z}_{sj} - \bar{\mathbf{z}}_s)(\mathbf{z}_{sj} - \bar{\mathbf{z}}_s)^{\top},
\qquad
\rho_{uv} = \frac{\Sigma_{uv}}{\sqrt{\Sigma_{uu}\Sigma_{vv}}}.
\label{eq:metrics-cov}
\end{equation}
The rows $\mathbf{z}_{sj}$ are the $n_s = m_s$ recorded population vectors or
the $n_s = K m_s$ generated ones, and $\bar{\mathbf{z}}_s$ is their mean. The
row count differs between the two sides, but each summand estimates the same
per-stimulus covariance without bias. Correlation is formed \emph{once}, from the
pooled $\Sigma$: per-stimulus correlation matrices are never averaged. A unit
with $\sqrt{\Sigma_{uu}} \le 10^{-12}$ gets undefined correlations.

\paragraph{Pattern, magnitude and error.}
Let $\mathcal{P}$ be the unordered pairs $u<v$, restricted for correlations to
pairs defined on both sides. Then
\begin{equation}
\text{pattern} = \operatorname{corr}_{\mathcal{P}}\bigl(\rho^{\mathrm{mod}}_{uv},\rho^{\mathrm{rec}}_{uv}\bigr),
\quad
\text{RMS ratio} = \frac{\lVert\Sigma^{\mathrm{mod}}_{\mathcal{P}}\rVert}{\lVert\Sigma^{\mathrm{rec}}_{\mathcal{P}}\rVert},
\quad
\text{error} = \frac{\lVert\Sigma^{\mathrm{mod}}_{\mathcal{P}}-\Sigma^{\mathrm{rec}}_{\mathcal{P}}\rVert}{\lVert\Sigma^{\mathrm{rec}}_{\mathcal{P}}\rVert},
\label{eq:metrics-pattern}
\end{equation}
where $\lVert\cdot\rVert$ is the root mean square over pairs. The pattern
compares \emph{correlations} and is scale-free. Magnitude and error compare
off-diagonal \emph{covariances}, in count units. The plotted pattern is raw. A
variant corrected by $\sqrt{R_{\mathrm{mod}}R_{\mathrm{rec}}}$ (Spearman--Brown
split-half reliabilities over odd/even draws and interleaved repeats) is
computed but not plotted.

\begin{figure}[h]
\includegraphics[width=0.99\linewidth]{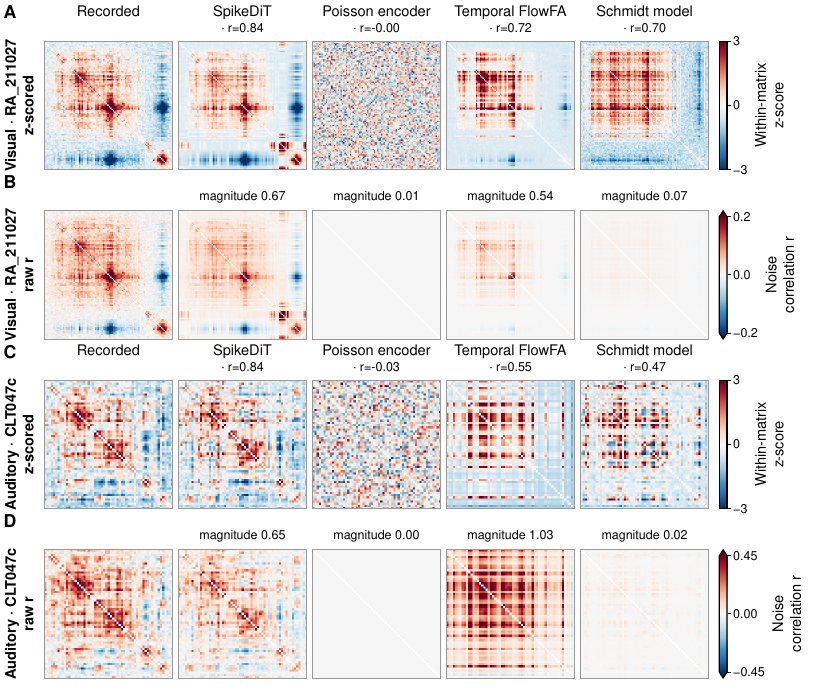}
\caption{\textbf{Noise-correlation matrices, z-scored and raw.}
Same as Figure~\ref{fig:shared-and-marginals}A, with units in the same order. (A, C) Z-scored matrices, same as Figure~\ref{fig:shared-and-marginals}. Each is standardised by its own off-diagonal mean and
standard deviation, so the pattern can be compared across models that vary in predicted covariance magnitude. Each title gives that session's
noise-pattern r (Figure~\ref{fig:shared-and-marginals}). (B, D) Raw noise correlation matrices. The scalebar 
is symmetric and shared by every model, per dataset. Each title gives the covariance magnitude
(RMS ratio; Figure~\ref{fig:shared-and-marginals}D metric, 1 = recorded magnitude). The ratio is computed on
off-diagonal covariances, not on the correlations drawn, so a model that
overstates single-unit variances can show faint correlations yet a ratio near
or above 1. Diagonals are blanked.
}
\label{fig:app-noise_matrices-1}
\end{figure}

\begin{figure}[h]
\includegraphics[width=0.99\linewidth]{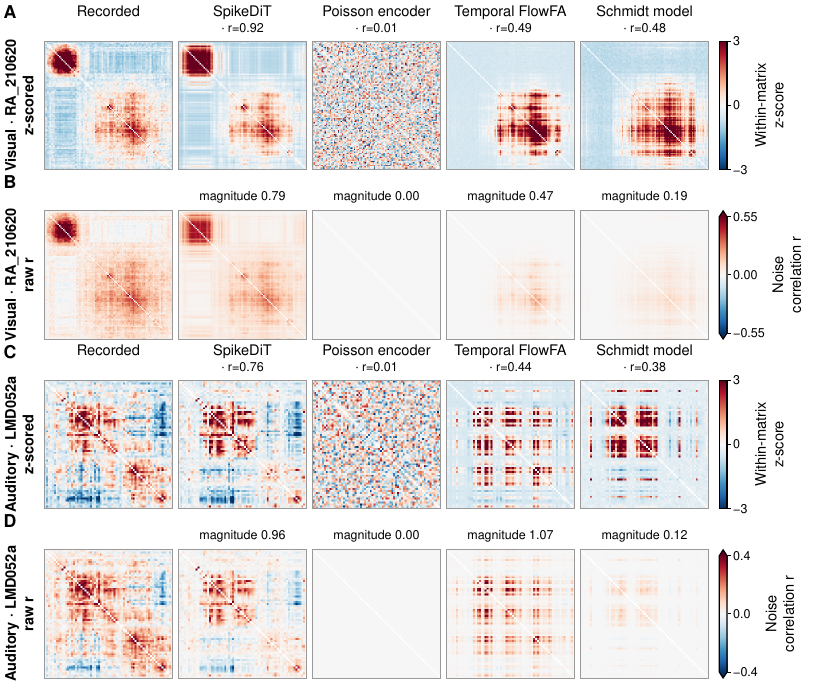}
\caption{\textbf{Noise-correlation matrices for two median sessions.}
Same as Appendix Figure~\ref{fig:app-noise_matrices-1} for one more session per dataset, chosen by
median noise pattern $r$ after ranking over sessions per dataset. 
}
\label{fig:app-noise_matrices-2}
\end{figure}

\paragraph{Displayed matrices.}
The main figures and Figures~\ref{fig:app-noise_matrices-1} and~\ref{fig:app-noise_matrices-2} show $\rho$ from
\eqref{eq:metrics-cov} for one session, computed from one draw of 256 samples, with units ordered
by average-linkage clustering of the recorded matrix. The \emph{raw} matrices are
the correlations themselves. The \emph{z-scored} matrices standardise the
off-diagonal entries by that matrix's own mean and standard deviation,
$\tilde\rho_{uv} = (\rho_{uv} - \bar\rho)/s_\rho$, shown on $\pm 3$. The z-score
removes each model's overall correlation amplitude, so the displays compare
\emph{pattern} alone. In the displayed sessions the off-diagonal RMS of $\rho$
differs 5- to 10-fold between the Schmidt model and SpikeDiT, and 60- to 100-fold
between Poisson and the recording. The transform is affine, so the pattern
score is identical on raw and z-scored matrices. The panels annotate each model with
its session's pattern (z-scored rows) and RMS ratio (raw rows). The RMS ratio is
computed on covariances, not the correlations drawn, so a model that overstates
single-unit variances can show faint correlations yet a ratio above~1. Poisson has no shared noise,
so its z-scored panel shows standardised Monte-Carlo noise.

\paragraph{Fano factor.}
Per unit,
$F_u = |V_u|^{-1}\sum_{s\in V_u} \widehat{\mathrm{Var}}_{su}/\widehat{\mathrm{E}}_{su}$,
using the same repeat-eligible stimuli and rows as \eqref{eq:metrics-cov}
($\mathrm{ddof}=1$). On Wingert each side's $V_u$ keeps stimuli where
\emph{its own} mean exceeds $10^{-6}$, so the recorded Fano is the same for every
model. On Cowley, $V_u$ requires a positive mean on \emph{both} sides. A stimulus
for which a model predicts an exactly zero mean is therefore also dropped from
the recorded Fano, so each model is plotted against its own recorded vector.
This happens for few of the 2{,}206 units, most often for SpikeDiT, which emits
binary spikes. Scatter correlations pool units across sessions.

\paragraph{Aggregation, uncertainty and missing values.}
Per-unit metrics are averaged over each session's finite units. Session values
are averaged with equal weight per session, never per unit or animal, and error
bars are $\pm 1$ SEM, $\mathrm{sd}_{\mathrm{ddof}=1}/\sqrt{n}$, over sessions.
Every bar and scatter is plotted from one $K=256$ bank of samples.
Undefined values (constant predictions, zero-variance units, too few repeats) are
NaN and excluded, never set to zero.

\paragraph{Paired tests of noise-correlation agreement.}
\label{app:noise_tests}
We tested the noise-correlation comparisons of Section~\ref{sec:shared} across sessions, pairing SpikeDiT with each baseline within session. On visual cortex we used the 24 sessions whose held-out test images meet the repeat criterion of Table~\ref{tab:datasets}; on auditory cortex, the 11 donor sessions of the main text. Each session contributes two endpoints: the pattern of Eq.~\eqref{eq:metrics-pattern}, and the magnitude error $|\ln\rho|$, where $\rho$ is the RMS ratio of Eq.~\eqref{eq:metrics-pattern}, so that over- and underestimation count equally. We applied an exact two-sided Wilcoxon signed-rank test to the paired differences, with the session as the unit of replication, and Holm-corrected the ten comparisons jointly. The Poisson baseline is not tested on pattern, because an independent model has no noise correlations and its pattern score is sampling noise. Every model is evaluated from one bank of $K=256$ samples per presentation. Table~\ref{tab:noise_tests} summarizes the results.

\begin{table}[h]
\centering
\caption{Paired session-level comparisons of noise-correlation agreement. Each cell gives the number of sessions in which SpikeDiT is closer to the recording, followed by the Holm-adjusted $p$-value of an exact two-sided Wilcoxon signed-rank test (ten comparisons). Visual cortex: held-out test images; auditory cortex: test sessions.}
\label{tab:noise_tests}
\small
\begin{tabular}{lcccc}
\toprule
& \multicolumn{2}{c}{Visual cortex (24 sessions)} & \multicolumn{2}{c}{Auditory cortex (11 sessions)} \\
\cmidrule(lr){2-3}\cmidrule(lr){4-5}
SpikeDiT vs & Pattern & Magnitude & Pattern & Magnitude \\
\midrule
Temporal FlowFA & 24/24, $1.2\times10^{-6}$ & 23/24, $5.0\times10^{-6}$ & 10/11, 0.0049 & 7/11, 0.28 \\
Schmidt model & 24/24, $1.2\times10^{-6}$ & 24/24, $1.2\times10^{-6}$ & 11/11, 0.0049 & 11/11, 0.0049 \\
Poisson & --- & 24/24, $1.2\times10^{-6}$ & --- & 11/11, 0.0049 \\
\bottomrule
\end{tabular}
\end{table}

\paragraph{ACG and CCG protocol.}
\label{app:acg-protocol}
All correlograms are computed on a $1\,\mathrm{ms}$ grid over
lags $|L| \le 50\,\mathrm{ms}$, from test presentations of stimuli with at
least six repeats. We follow the implementation in \texttt{npyx} \citep{npyxbeau2021}: for a
trial $i$ --- one presentation of stimulus $s(i)$, or one model draw of it ---
with spike counts $x_{i,u}(t)$, $t = 1,\dots,T$ ($T = 200$ and
$1000\,\mathrm{ms}$ for Cowley and Wingert), we form within-trial products only,
\begin{equation}
C_{uv}(L) = \frac{1}{T-|L|}\sum_{i} w_i \sum_{t} x_{i,u}(t)\,x_{i,v}(t+L),
\qquad
w_i = \frac{1}{S\,n_{s(i)}\,K},
\label{eq:acg-total}
\end{equation}
where the sum over $t$ runs over the $T-|L|$ pairs of bins that both fall inside
the trial. $S$ is the number of eligible stimuli, $n_s$ the number of
presentations of stimulus $s$, and $K$ the number of draws per presentation
($K = 32$ for the models, $K = 1$ for the recording). The weights give every stimulus equal weight, and
dividing by $T-|L|$ corrects for the shrinking overlap at long lags. No products
are formed across trials, and nothing is smoothed. The correlogram is total, not
stimulus-residual: no shift predictor is subtracted. The ACG is $C_{uu}$ with
lag~0 (the self-spike term) excluded; the CCG is $C_{uv}$, $u \ne v$, and keeps
lag~0.

\paragraph{Normalisation.}
Curves are reported as conditional rates in spikes per second
\begin{equation}
R_{uv}(L) = \frac{C_{uv}(L)}{\bar r_u}\cdot\frac{1000}{\Delta},
\qquad
\bar r_u = \frac{1}{T}\sum_i w_i \sum_t x_{i,u}(t),
\label{eq:acg-rate}
\end{equation}
where $\Delta = 1\,\mathrm{ms}$ is the bin width. $R_{uv}(L)$ is the firing rate
of unit $v$ at lag $L$ given a spike of unit $u$ at lag 0, also following the \texttt{npyx} 
\citep{npyxbeau2021} implementation. At long lags it approaches $v$'s mean rate. Each model curve is
normalised by that model's own $\bar r_u$. Agreement with the recording is the
Pearson correlation across lags, which is invariant to this per-curve scale.

\paragraph{Models and placement.}
SpikeDiT emits binary spikes on a $1\,\mathrm{ms}$ grid. The baselines emit
$20\,\mathrm{ms}$ counts, which must be placed on the $1\,\mathrm{ms}$ grid before
\eqref{eq:acg-total} applies. We implemented two placements, each preserving every
bin total exactly; the 1\,ms timing figures and tables use random placement. \emph{Even} placement is a deterministic midpoint comb, putting
the $j$-th of $n$ spikes at offset $\lfloor (j+\tfrac12)\,20/n \rfloor$.
\emph{Random} placement draws offsets iid-uniformly, with replacement. Sampling
without replacement is not possible, because some of the baselines can emit more than 20 spikes
into a 20-slot bin. SpikeDiT is identical under both placements. Static FlowFA emits one
window-long bin per trial and is excluded.

\paragraph{Point-process baselines at 1\,ms.}
\label{app:glm}
To separate learned timing from output resolution, we also compare against models that generate spikes at 1\,ms. \emph{Poisson (1\,ms)} is the independent Poisson encoder of Appendix~\ref{app:baselines} trained on 1\,ms bins, with a peak learning rate of $2\times10^{-3}$ on both datasets. Two GLMs in the style of \citet{pillow2008spatiotemporal} add heads that are fitted per session on top of its frozen stimulus drive: unit $n$ emits Poisson counts in 1\,ms bin $t$ with rate
\begin{equation}
\lambda_n(t)=\operatorname{softplus}\Bigl(\eta_n(t)+b_n+\sum_{\ell=1}^{20}h_n(\ell)\,y_n(t-\ell)+\sum_{m\neq n}\sum_{\ell=1}^{10}c_{nm}(\ell)\,y_m(t-\ell)\Bigr),
\label{eq:glm}
\end{equation}
where $y$ are the model's own spikes, $b_n$ is a per-unit bias, and $\eta_n(t)=\operatorname{softplus}^{-1}\bigl(\lambda^{0}_n(t)\bigr)$ is the rate $\lambda^0_n(t)$ of Poisson (1\,ms) mapped through the inverse softplus. \emph{+ spike history} learns the self-history filter $h_n$, a 2\,ms refractory box plus five log-raised-cosine bumps peaking between 1 and 12\,ms, with $c_{nm}=0$. \emph{+ coupling} adds coupling filters $c_{nm}$ between all units of a session, each built from three bumps peaking between 1 and 5\,ms, and is initialized from the + spike history fit. To prevent runaway excitation in free-running generation, each unit's excitatory filter mass $R_n=\sum_{\ell}\mathrm{relu}(h_n(\ell))+\sum_{m\neq n}\sum_{\ell}\mathrm{relu}(c_{nm}(\ell))$ is capped: if $R_n>0.9$, all positive basis weights into unit $n$ are scaled by $0.9/R_n$. Because the softplus is 1-Lipschitz, this keeps the branching ratio of the dominating linear process below one.

The heads are fitted on each session's training split by teacher-forced Poisson negative log-likelihood, with Adam (learning rate 0.03, 0.003 for the coupling filters, cosine decay to a tenth, minibatches of 128\,s of recording) for 2,400 steps. One tenth of the training presentations selects the early-stopping step; doubling the steps from 1,200 to 2,400 changed the held-out likelihood gain by at most 0.0003 bits per spike in the median over sessions. On visual cortex, the history starts empty at stimulus onset in fitting and generation; on auditory cortex, fitting uses the recorded spikes of the preceding 20\,ms, and generation starts with a 500\,ms free-running burn-in. Before evaluation, both GLMs passed a free-running check on the validation split: in at least 90\% of sessions, generated spike counts were within 10\% of the recorded ones, runaway bursts were no more frequent than in Poisson (1\,ms) or the recording, and the mean correlation of window counts with the recording stayed within 0.02 of that of Poisson (1\,ms). All three 1\,ms models are sampled free-running from their own spikes, for the same presentations and number of draws as SpikeDiT.

\begin{figure}[t]
\centering
\includegraphics[width=0.99\linewidth]{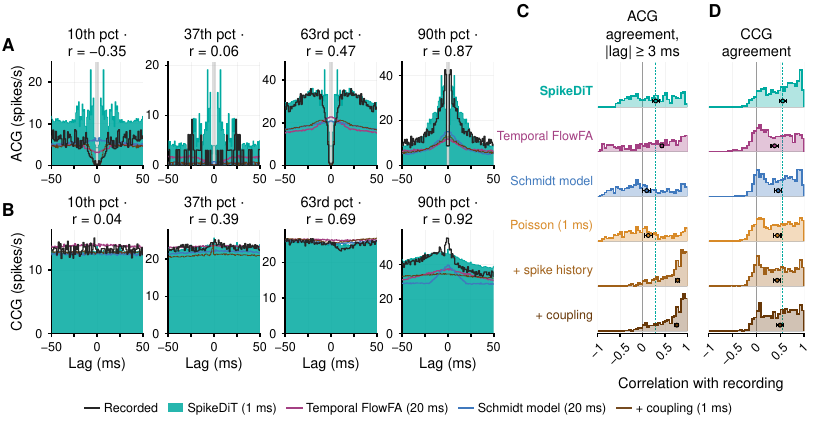}
\caption{\textbf{Spike timing at 1\,ms resolution in auditory cortex.} Same as Figure~\ref{fig:spike_timing}, for the 11 auditory cortex sessions.}
\label{fig:app-spike-timing-auditory}
\end{figure}

\paragraph{Spike timing against 1\,ms baselines.}
\label{app:timing-glm}
Table~\ref{tab:app-timing-glm} reports the timing and population metrics of all models, Table~\ref{tab:app-timing-glm-wins} counts the sessions in which SpikeDiT is closer to the recording than each model, and Figure~\ref{fig:app-spike-timing-auditory} shows Figure~\ref{fig:spike_timing} for auditory cortex. CCG agreement is computed for the 66 pairs among each session's 12 highest-rate units. ACG agreement is computed at lags of 3 to 50\,ms on both datasets: at shorter lags, the recorded ACG reflects refractoriness and the censored period that spike detection imposes after each detected spike~\citep{hill2011quality}; the shortest inter-spike interval we observe in the visual recordings is 1.73\,ms. Including these lags favours the spike-history GLMs, whose filters reproduce the short-lag dip: at all lags, they agree better with the recorded ACGs than SpikeDiT on both datasets. At lags of 3 to 50\,ms, SpikeDiT is comparable to the 1\,ms models on visual cortex (closer to the recording in 16, 9 and 15 of 23 sessions against Poisson (1\,ms), + spike history and + coupling), and on auditory cortex the spike-history GLMs agree better in all 11 sessions. SpikeDiT agrees best with the recorded CCGs on both datasets; on visual cortex its margin over Poisson (1\,ms), which generates no trial-to-trial correlations, is small, as the total CCG largely reflects stimulus-locked structure.

The residual-CCG fraction explained (FE) isolates the trial-to-trial part. For all pairs of units firing at least 2 spikes/s, we compute 1\,ms CCGs at lags $|L|\le 50$\,ms of the responses minus their stimulus mean, normalised by the recorded rates. With recorded repeats split into halves $A$ and $B$ (averaged over 16 random splits) and model draws into halves $M_1$ and $M_2$, $\mathrm{FE}=1-\sum(C_A-C_{M_1})(C_B-C_{M_2})/\sum C_A C_B$, summed over pairs and lags and symmetrised over the halves; 0 is the value of a model without residual covariance and 1 that of a perfect model. SpikeDiT has the highest FE on both datasets and exceeds each 1\,ms model in all 23 visual and at least 8 of 11 auditory sessions. On the fine component of the residual CCG (the residual minus its expectation under 20\,ms interval jitter), which includes synchrony within $\pm1$\,ms, SpikeDiT exceeds each 1\,ms model in all 23 visual sessions; on auditory cortex, SpikeDiT and the + coupling GLM are comparable (SpikeDiT is higher in 6 of 11 sessions).

\begin{table}[h]
\centering
\caption{Spike timing, population structure and noise-corrected $R^2$, mean $\pm$ s.e.m.\ over sessions; $R^2$ uses the same sessions as the other columns. Metrics as in Figures~\ref{fig:spike_timing} and~\ref{fig:shared-and-marginals}C--D; all-lag ACG agreement uses $1 \leq |\ell| \leq 50$\,ms; FE is the residual-CCG fraction explained. Bold: highest $R^2$, $r$ or FE; for the covariance magnitude $\rho$, the smallest mean $|\ln \rho|$; for the Fano factor, the smallest mean $|\hat F - F|$ from the recorded value $F$.}
\label{tab:app-timing-glm}
\small
\setlength{\tabcolsep}{3pt}
\footnotesize
\begin{tabular*}{\linewidth}{@{\extracolsep{\fill}}lcccc@{}}
\toprule
Model & Mean $R^2$ & Noise corr.\ pattern $r$ & Cov.\ magnitude & Fano factor \\
\midrule
\multicolumn{5}{l}{\textit{Visual cortex (23 sessions)}} \\
Recording & --- &  &  & $1.220 \pm 0.049$ \\
SpikeDiT & $\mathbf{0.627 \pm 0.018}$ & $\mathbf{0.890 \pm 0.019}$ & $\mathbf{0.736 \pm 0.010}$ & $\mathbf{1.271 \pm 0.030}$ \\
Temporal FlowFA$^\dagger$ & $0.544 \pm 0.019$ & $0.662 \pm 0.045$ & $0.549 \pm 0.020$ & $1.459 \pm 0.144$ \\
Schmidt model$^\dagger$ & $0.569 \pm 0.016$ & $0.546 \pm 0.062$ & $0.144 \pm 0.010$ & $1.021 \pm 0.003$ \\
Poisson (20\,ms)$^\dagger$ & $0.590 \pm 0.018$ & $-0.002 \pm 0.003$ & $0.008 \pm 0.001$ & $1.000 \pm {<}\,0.001$ \\
Poisson (1\,ms) & $0.498 \pm 0.017$ & $-0.002 \pm 0.004$ & $0.008 \pm 0.001$ & $1.000 \pm {<}\,0.001$ \\
\;\; + spike history & $0.498 \pm 0.017$ & $-0.004 \pm 0.002$ & $0.008 \pm 0.001$ & $0.991 \pm 0.003$ \\
\;\; + coupling & $0.498 \pm 0.017$ & $0.293 \pm 0.038$ & $0.019 \pm 0.003$ & $0.984 \pm 0.004$ \\
\midrule
\multicolumn{5}{l}{\textit{Auditory cortex (11 sessions)}} \\
Recording & --- &  &  & $1.910 \pm 0.182$ \\
SpikeDiT & $0.480 \pm 0.047$ & $\mathbf{0.729 \pm 0.028}$ & $\mathbf{0.861 \pm 0.161}$ & $\mathbf{2.374 \pm 0.158}$ \\
Temporal FlowFA$^\dagger$ & $0.465 \pm 0.048$ & $0.454 \pm 0.037$ & $1.547 \pm 0.368$ & $3.702 \pm 2.230$ \\
Schmidt model$^\dagger$ & $0.490 \pm 0.049$ & $0.177 \pm 0.065$ & $0.032 \pm 0.013$ & $1.010 \pm 0.004$ \\
Poisson (20\,ms)$^\dagger$ & $\mathbf{0.496 \pm 0.050}$ & $-0.017 \pm 0.008$ & $0.005 \pm 0.001$ & $1.000 \pm {<}\,0.001$ \\
Poisson (1\,ms) & $0.475 \pm 0.048$ & $-0.021 \pm 0.013$ & $0.005 \pm 0.001$ & $1.000 \pm {<}\,0.001$ \\
\;\; + spike history & $0.472 \pm 0.047$ & $-0.017 \pm 0.016$ & $0.004 \pm 0.001$ & $0.937 \pm 0.007$ \\
\;\; + coupling & $0.471 \pm 0.047$ & $0.289 \pm 0.017$ & $0.031 \pm 0.005$ & $0.931 \pm 0.008$ \\
\bottomrule
\end{tabular*}
\par\medskip
\begin{tabular*}{\linewidth}{@{\extracolsep{\fill}}lcccc@{}}
\toprule
Model & ACG $r$ ($|\ell|\geq3$\,ms) & ACG $r$ (all lags) & CCG $r$ & Residual CCG FE \\
\midrule
\multicolumn{5}{l}{\textit{Visual cortex (23 sessions)}} \\
SpikeDiT & $0.548 \pm 0.019$ & $0.548 \pm 0.015$ & $\mathbf{0.835 \pm 0.018}$ & $\mathbf{0.787 \pm 0.032}$ \\
Temporal FlowFA$^\dagger$ & $\mathbf{0.601 \pm 0.029}$ & $0.308 \pm 0.016$ & $0.612 \pm 0.030$ & $0.371 \pm 0.031$ \\
Schmidt model$^\dagger$ & $0.561 \pm 0.023$ & $0.293 \pm 0.015$ & $0.765 \pm 0.021$ & $0.308 \pm 0.025$ \\
Poisson (20\,ms)$^\dagger$ & $0.431 \pm 0.023$ & $0.253 \pm 0.017$ & $0.695 \pm 0.025$ & $0.000 \pm {<}\,0.001$ \\
Poisson (1\,ms) & $0.477 \pm 0.026$ & $0.273 \pm 0.017$ & $0.825 \pm 0.019$ & $-0.001 \pm {<}\,0.001$ \\
\;\; + spike history & $0.552 \pm 0.019$ & $\mathbf{0.735 \pm 0.013}$ & $0.821 \pm 0.019$ & $0.000 \pm 0.001$ \\
\;\; + coupling & $0.519 \pm 0.019$ & $0.717 \pm 0.014$ & $0.821 \pm 0.020$ & $0.020 \pm 0.003$ \\
\midrule
\multicolumn{5}{l}{\textit{Auditory cortex (11 sessions)}} \\
SpikeDiT & $0.293 \pm 0.080$ & $0.462 \pm 0.074$ & $\mathbf{0.548 \pm 0.073}$ & $\mathbf{0.143 \pm 0.225}$ \\
Temporal FlowFA$^\dagger$ & $0.431 \pm 0.037$ & $0.348 \pm 0.027$ & $0.377 \pm 0.074$ & $-2.852 \pm 1.058$ \\
Schmidt model$^\dagger$ & $0.093 \pm 0.087$ & $-0.079 \pm 0.063$ & $0.454 \pm 0.076$ & $0.107 \pm 0.045$ \\
Poisson (20\,ms)$^\dagger$ & $0.125 \pm 0.082$ & $-0.052 \pm 0.059$ & $0.434 \pm 0.073$ & $0.000 \pm {<}\,0.001$ \\
Poisson (1\,ms) & $0.127 \pm 0.088$ & $-0.056 \pm 0.060$ & $0.437 \pm 0.075$ & $-0.001 \pm 0.001$ \\
\;\; + spike history & $\mathbf{0.783 \pm 0.042}$ & $\mathbf{0.838 \pm 0.038}$ & $0.433 \pm 0.073$ & $0.000 \pm 0.001$ \\
\;\; + coupling & $0.763 \pm 0.045$ & $0.833 \pm 0.040$ & $0.493 \pm 0.075$ & $0.052 \pm 0.023$ \\
\bottomrule
\end{tabular*}
\vspace{2pt}
{\footnotesize $^\dagger$20\,ms counts, placed at random within bins.\par}
\end{table}

\begin{table}[h]
\centering
\caption{Sessions in which SpikeDiT is closer to the recording than each model (won / total), by the criteria of Table~\ref{tab:app-timing-glm}.}
\label{tab:app-timing-glm-wins}
\small
\setlength{\tabcolsep}{3pt}
\begin{adjustbox}{max width=\textwidth}
\begin{tabular}{lccccccc}
\toprule
SpikeDiT vs & ACG $r$ & ACG $r$ & CCG $r$ & Noise corr. & Cov. & Resid. CCG & Fano \\
& ($|\ell| \geq 3$\,ms) & (all lags) &  & pattern $r$ & magnitude & FE & factor \\
\midrule
\multicolumn{8}{l}{\textit{Visual cortex (23 sessions)}} \\
Temporal FlowFA$^\dagger$ & $4/23$ & $23/23$ & $23/23$ & $23/23$ & $23/23$ & $23/23$ & $17/23$ \\
Schmidt model$^\dagger$ & $7/23$ & $23/23$ & $23/23$ & $23/23$ & $23/23$ & $23/23$ & $12/23$ \\
Poisson (1\,ms) & $16/23$ & $23/23$ & $17/23$ & $23/23$ & $23/23$ & $23/23$ & $12/23$ \\
\;\; + spike history & $9/23$ & $0/23$ & $17/23$ & $23/23$ & $23/23$ & $23/23$ & $12/23$ \\
\;\; + coupling & $15/23$ & $0/23$ & $17/23$ & $23/23$ & $23/23$ & $23/23$ & $14/23$ \\
\midrule
\multicolumn{8}{l}{\textit{Auditory cortex (11 sessions)}} \\
Temporal FlowFA$^\dagger$ & $3/11$ & $7/11$ & $11/11$ & $10/11$ & $7/11$ & $10/11$ & $4/11$ \\
Schmidt model$^\dagger$ & $9/11$ & $11/11$ & $11/11$ & $11/11$ & $11/11$ & $8/11$ & $6/11$ \\
Poisson (1\,ms) & $9/11$ & $11/11$ & $10/11$ & $11/11$ & $11/11$ & $9/11$ & $6/11$ \\
\;\; + spike history & $0/11$ & $0/11$ & $11/11$ & $11/11$ & $11/11$ & $9/11$ & $6/11$ \\
\;\; + coupling                           & $0/11$ & $0/11$ & $9/11$ & $11/11$ & $11/11$ & $8/11$ & $7/11$ \\
\bottomrule
\end{tabular}
\end{adjustbox}\par
\vspace{2pt}
{\footnotesize $^\dagger$20\,ms counts, placed at random within bins.\par}
\end{table}

\paragraph{Correlograms on a common 20\,ms grid.}
\label{app:acg20}
To compare correlograms without placing baseline counts within bins, we also computed them from every model's 20\,ms counts: SpikeDiT's 1\,ms spikes and the recording are summed exactly into 20\,ms bins, and the baselines' samples are used as generated. The estimator \eqref{eq:acg-total}, the normalisation and the agreement measure are unchanged, with $\Delta=20\,\mathrm{ms}$. ACGs use lags of 20 to 100\,ms (lag~0 excluded) and CCGs lags of $-100$ to $+100$\,ms, on the units and unit pairs of the 1\,ms analysis whose recorded correlogram is defined on these lags, with $K=32$ draws per presentation; on auditory cortex we also report ACG lags up to 500\,ms. Table~\ref{tab:acg20} reports the median agreement over units or pairs. On auditory cortex, SpikeDiT agrees best with the recording on every measure, and its ACG agreement exceeds that of each baseline in 10 or 11 of 11 sessions. On visual cortex, the models are not separated: SpikeDiT is slightly ahead of the Poisson and Schmidt models on the ACG, and the CCGs agree almost equally. With 200\,ms trials, a 20\,ms correlogram of visual cortex mostly reflects the stimulus-driven PSTH: a reference model with the recording's own PSTH and no within-trial dependence between spikes already reaches a median ACG agreement of 0.974, close to the split-half ceiling of 0.987.

\begin{table}[h]
\centering
\caption{Correlogram agreement on a common 20\,ms grid: median Pearson correlation between recorded and generated ACGs (over units) or CCGs (over unit pairs), 23 visual and 11 auditory cortex sessions. The PSTH-only reference uses the recording's own PSTH and no dependence between spikes; it and the split-half ceiling are computed on the units where both can be estimated (89--100\%).}
\label{tab:acg20}
\small
\begin{adjustbox}{max width=\textwidth}
\begin{tabular}{lccccc}
\toprule
& \multicolumn{2}{c}{Visual cortex} & \multicolumn{3}{c}{Auditory cortex} \\
\cmidrule(lr){2-3}\cmidrule(lr){4-6}
& ACG, $\pm100$\,ms & CCG, $\pm100$\,ms & ACG, $\pm100$\,ms & ACG, $\pm500$\,ms & CCG, $\pm100$\,ms \\
\midrule
SpikeDiT & \textbf{0.955} & \textbf{0.991} & \textbf{0.943} & \textbf{0.948} & \textbf{0.914} \\
Poisson & 0.947 & 0.986 & 0.907 & 0.909 & 0.866 \\
Temporal FlowFA & 0.887 & 0.967 & 0.849 & 0.852 & 0.642 \\
Schmidt model & 0.949 & 0.987 & 0.897 & 0.905 & 0.840 \\
\midrule
PSTH-only reference & 0.974 & 0.987 & 0.931 & 0.950 & 0.960 \\
Split-half ceiling & 0.987 & 0.996 & 0.993 & 0.990 & 0.984 \\
\bottomrule
\end{tabular}
\end{adjustbox}
\end{table}

\FloatBarrier

%%%%%%%%%%%%%%%%%%%%%%%

\section{Tokenizer ablation}
\label{app:tokenizer_ablation}

The un-regularized tokenizer arm of Table~\ref{tab:ablation} replaces our
frozen tokenizer with another checkpoint of the same variational family, trained on the same exact large dataset (which does not include any of the two datasets used in this paper), with
the same latent width, token geometry and thresholded binary emission, and
changes only latent regularisation. 
The latent scale is recalibrated for each tokenizer from $50$ training batches ($0.5037$ for the reported tokenizer, $0.4143$ for the weak
one); it divides the encoder's output to form the flow target and is undone before decoding, both in training and evaluation.

The two tokenizers are nearly equally good autoencoders. Before
training, for each run we encode recorded validation trials with its frozen tokenizer and decode them again. This ``roundtrip'' bypasses the flow model entirely and measures
how faithfully the tokenizer alone represents and reconstructs one observed trial. We then correlate the reconstruction with the recorded response: across trials, taking each unit's window count
(rate), and within each trial and unit, taking the time course in $33$\,ms bins (temporal), each averaged over units. On the same $20$ validation batches, all
from one $96$-unit session, the reported tokenizer reaches $0.9945$ (rate) and
$0.9957$ (temporal) and the unregularized one $0.9621$ and $0.9359$. 
Our interpretation is that a near-perfect reconstruction performance is therefore not sufficient for a tokenizer to excel in supporting stimulus-conditioned generation.

\section{Additional ablations}
\label{app:ablations}

This appendix details three ablations summarized in Section~\ref{sec:ablations}: tokenizers trained only on the target dataset (Appendix~\ref{app:dataset_tokenizers}), a Gaussian in place of the flow (Appendix~\ref{app:latent_gaussian}), and an LDNS-style model trained on single sessions (Appendix~\ref{app:ldns_style}).

\subsection{Tokenizers trained on each dataset only}
\label{app:dataset_tokenizers}

To test how much SpikeDiT relies on pretraining the tokenizer on other data, we trained one tokenizer per dataset, only on the training portion of that dataset's sessions, and retrained both primary models on them.

\paragraph{Setup.}
Both tokenizers have the architecture and training recipe of the reported tokenizer (Appendix~\ref{app:tokenizer}, Tables~\ref{tab:tokenizer_arch} and~\ref{tab:tokenizer_training}), with $31{,}000$ training steps instead of $62{,}500$. The visual cortex tokenizer was trained on all $50$ sessions, excluding the presentation of every validation and test image ($48.1$\,h); the auditory cortex tokenizer on the training split of all $68$ sessions ($43.1$\,h). Neither saw any response that we evaluate, and both reconstruct training data about as well as the reported tokenizer (correlation with the recorded spike trains at $20$\,ms resolution of $0.989$, against $0.991$). We retrained both primary models, on visual cortex with the reported configuration, seed and number of steps (Table~\ref{tab:hparams}), so that only the tokenizer and its latent scale changed. Each retrained model is compared with the primary model within session, under the same evaluation, on the test images (visual) and the test sessions (auditory). Wilcoxon signed-rank tests are Holm-corrected over all scored metrics of each dataset ($24$ visual and $25$ auditory, not all shown).

\paragraph{Results.}
There is no detected difference in the noise-correlation pattern on either dataset (Table~\ref{tab:dataset_tokenizers}). On visual cortex, mean prediction is slightly but significantly higher with the dataset-only tokenizer (noise-corrected $R^2$ of $0.648$ against $0.638$, higher in 29 of 37 sessions, Holm $p=0.0012$). On auditory cortex, mean prediction does not differ detectably, and only the mean predicted spike count changes significantly after correction ($+1.1\%$, higher in 10 of 11 sessions, Holm $p=0.049$). On visual cortex, some second-order magnitudes also shift: the Fano factor falls slightly, toward the recording, and the error of the lag-20\,ms cross-covariance increases, while the covariance magnitude does not change significantly. With one encoding model per tokenizer, these shifts cannot be separated from seed-to-seed variation. The dataset-only tokenizers also differ from the reported one in more than the training corpus, for example in training length, so the comparison is between two tokenizer recipes rather than a test of the corpus alone.

\begin{table}[h!]
\caption{SpikeDiT with the reported tokenizer and with a tokenizer trained only on the target dataset. Values are session means. $\Delta$: mean paired difference (dataset-only minus reported) with its $95\%$ session-bootstrap interval. Higher: sessions in which the dataset-only model is higher. Holm $p$: Holm-corrected Wilcoxon signed-rank test. Lag-20\,ms: noise cross-covariance between neuron pairs at a lag of one $20$\,ms bin.}
\label{tab:dataset_tokenizers}
\centering
\small
\setlength{\tabcolsep}{3pt}
\begin{adjustbox}{max width=\textwidth}
\begin{tabular}{lcccccc}
\toprule
& Recording & Reported tok. & Dataset-only tok. & $\Delta$ [95\% CI] & Higher & Holm $p$ \\
\midrule
\multicolumn{7}{l}{\emph{Visual cortex (37 sessions; repeat-based metrics on 23)}} \\
Noise-corrected $R^2$ & --- & $0.638$ & $0.648$ & $+0.0105$ [$+0.0061$, $+0.0151$] & 29/37 & $0.0012$ \\
Predicted / recorded spike count & $1.000$ & $0.995$ & $0.992$ & $-0.0031$ [$-0.0059$, $-0.0005$] & 14/37 & $1.00$ \\
Fano factor & $1.220$ & $1.271$ & $1.264$ & $-0.0070$ [$-0.0096$, $-0.0044$] & 4/23 & $7.2\times10^{-4}$ \\
Noise-correlation pattern $r$ & --- & $0.890$ & $0.890$ & $-0.0001$ [$-0.0096$, $+0.0082$] & 9/23 & $1.00$ \\
Off-diagonal cov.\ magnitude & $1.000$ & $0.736$ & $0.751$ & $+0.0148$ [$-0.0009$, $+0.0303$] & 16/23 & $1.00$ \\
Lag-20\,ms pattern $r$ & --- & $0.856$ & $0.845$ & $-0.0118$ [$-0.0160$, $-0.0079$] & 1/23 & $1.1\times10^{-5}$ \\
Lag-20\,ms error $\downarrow$ & --- & $0.464$ & $0.480$ & $+0.0162$ [$+0.0101$, $+0.0227$] & 20/23 & $0.0014$ \\
\midrule
\multicolumn{7}{l}{\emph{Auditory cortex (11 sessions)}} \\
Noise-corrected $R^2$ & --- & $0.480$ & $0.483$ & $+0.0035$ [$-0.0003$, $+0.0072$] & 8/11 & $1.00$ \\
Fano factor & $1.910$ & $2.374$ & $2.352$ & $-0.0218$ [$-0.0600$, $+0.0147$] & 4/11 & $1.00$ \\
Noise-correlation pattern $r$ & --- & $0.729$ & $0.713$ & $-0.0160$ [$-0.0356$, $-0.0007$] & 3/11 & $1.00$ \\
Off-diagonal cov.\ magnitude & $1.000$ & $0.861$ & $0.825$ & $-0.0355$ [$-0.0651$, $-0.0048$] & 4/11 & $1.00$ \\
\bottomrule
\end{tabular}
\end{adjustbox}
\end{table}

\FloatBarrier

\subsection{Latent Gaussian generator}
\label{app:latent_gaussian}

This ablation asks whether flow matching is needed, or whether a Gaussian over the same tokens suffices. It replaces the flow by a stimulus-conditioned Gaussian over the token grid $\mathbf{Z}\in\mathbb{R}^{N_s\times T_z\times D}$ of each trial and keeps the rest of SpikeDiT.

\paragraph{Model.}
Each token $Z_{it}\in\mathbb{R}^{D}$, of neuron $i$ at token position $t$, is the sum of a mean, a shared term and a private term,
\begin{equation}
Z_{it}=\mu_{it}+F_{it}\,h+L_{it}\,\epsilon_{it},\qquad h\sim\mathcal{N}(0,I_R),\quad \epsilon_{it}\sim\mathcal{N}(0,I_D).
\label{eq:latent_gaussian}
\end{equation}
The shared factor $h$ is drawn once per trial and enters every token through the loadings $F_{it}\in\mathbb{R}^{D\times R}$, with $R=32$; it carries all dependence across neurons and time. The private noise $\epsilon_{it}$ is drawn independently for each token and, through the lower-triangular $L_{it}\in\mathbb{R}^{D\times D}$, adds variability specific to that token. The whole grid is therefore Gaussian, with $\operatorname{Cov}(Z_{it},Z_{ju})=F_{it}F_{ju}^{\top}+\delta_{ij}\delta_{tu}\,L_{it}L_{it}^{\top}$. This is the factor-analysis form of FlowFA (Appendix~\ref{app:model_comparison}), applied to tokens instead of transformed counts, with stimulus-dependent loadings.

\paragraph{Stimulus conditioning.}
$\mu_{it}$, $F_{it}$ and $L_{it}$ are linear functions of the output of SpikeDiT's transformer (Section~\ref{sec:joint_flow}) at token $(i,t)$, so all three depend on the stimulus, the neuron and the token position. The transformer receives the conditioning $c(x,s)$ and the neuron queries, but no noisy token grid and no flow time. The stimulus encoder and readout architectures, frozen tokenizer, thresholded decoder and training recipe are those of SpikeDiT (Table~\ref{tab:hparams}). The Gaussian head has $2.49$M parameters, against $2.46$M for the flow head.

\paragraph{Training and sampling.}
The objective is Eq.~\eqref{eq:crps_objective} with $\mathcal{L}_{\mathrm{FM}}$ replaced by the exact negative log-likelihood of the recorded token grid under Eq.~\eqref{eq:latent_gaussian}, which the Woodbury identity makes cheap (one $R\times R$ Cholesky factorization per trial). The CRPS term and its dose ($\alpha=0.05$) are those of SpikeDiT. Sampling is closed-form: we draw $h$ and every $\epsilon_{it}$ once, evaluate Eq.~\eqref{eq:latent_gaussian}, and decode the tokens as in SpikeDiT. No ODE is integrated, so the CRPS gradients pass through reparameterized samples rather than a solver.

\paragraph{Results.}
Under the same evaluation as SpikeDiT (validation images, $K{=}256$ draws per presentation), the Gaussian is less accurate in noise-corrected $R^2$, spike count and Fano factor in every session, and in covariance error in 22 of 23 (Table~\ref{tab:latent_gaussian}). Its noise-correlation pattern is also less accurate than SpikeDiT's (Wilcoxon signed-rank $p=4.8\times10^{-7}$). Its covariance magnitude is close to $1$ on average, but varies more across sessions ($0.60$ to $1.34$, against $0.63$ to $0.82$).

\begin{table}[h!]
\caption{Latent Gaussian and SpikeDiT on visual cortex. Values are session means. Covariance error: Eq.~\eqref{eq:metrics-pattern}. Better: sessions in which the latent Gaussian is the more accurate model (for spike count and covariance magnitude, closer to 1).}
\label{tab:latent_gaussian}
\centering
\small
\begin{tabular}{lccccc}
\toprule
& $n$ & Recording & SpikeDiT & Latent Gaussian & Better \\
\midrule
Noise-corrected $R^2$ & 37 & --- & $0.638$ & $0.434$ & 0/37 \\
Predicted / recorded spike count & 37 & $1.000$ & $0.995$ & $0.879$ & 0/37 \\
Fano factor & 23 & $1.220$ & $1.271$ & $2.861$ & 0/23 \\
Noise-correlation pattern $r$ & 23 & --- & $0.890$ & $0.694$ & 1/23 \\
Off-diagonal cov.\ magnitude & 23 & $1.000$ & $0.736$ & $0.983$ & 17/23 \\
Covariance error $\downarrow$ & 23 & --- & $0.317$ & $0.452$ & 1/23 \\
\bottomrule
\end{tabular}
\end{table}

\FloatBarrier

\subsection{LDNS-style comparison}
\label{app:ldns_style}

LDNS \citep{kapoor2024ldns} compresses the binned response of a recorded population with an autoencoder whose input is that population's fixed set of neurons (Appendix~\ref{app:model_comparison}), so the autoencoder and any generator trained on its latents serve a single session. SpikeDiT's per-neuron tokenizer instead maps every neuron into the same token space, so one model is trained on all sessions of a dataset. Training across sessions is thus a capability of per-neuron tokenization that a per-session population autoencoder lacks, and our comparison includes it by design: an LDNS-style model trained on one session against SpikeDiT trained on all sessions.

\paragraph{Model.}
For each of four sessions, we trained the original LDNS autoencoder (a $32$-dimensional latent per time bin, $20$\,ms on visual and $10$\,ms on auditory cortex, decoded to Poisson rates) on that session's training data, and then a stimulus-conditioned generator on its frozen latents. To match SpikeDiT's conditioning, sampler and calibration, the generator uses its stimulus encoder, readout, flow transformer and projected CRPS term, with the multi-session training recipe of each dataset and its own best learning rate (Appendix~\ref{app:lr_sweep}). Spike counts are drawn from the decoded Poisson rates.

\paragraph{Evaluation.}
To pick neither easy nor hard sessions, we chose, per dataset, the two sessions whose average rank over metrics by SpikeDiT's score is closest to the median (visual: 96 units each, from one animal; auditory: 22 and 45 units). Both models are scored on $20$\,ms counts with $K{=}256$ draws per presentation and the metrics of Appendix~\ref{app:metrics}, on validation images (visual) or test presentations (auditory).

\paragraph{Results.}
The LDNS-style model is less accurate than SpikeDiT in mean prediction and noise correlations on every session (Table~\ref{tab:ldns_style}); the $95\%$ stimulus-bootstrap intervals of the rate-$r$ and PSTH-$r$ differences lie between $-0.40$ and $-0.09$. It also generates too few spikes and too little covariance. At a lag of one $20$\,ms bin, its noise-covariance pattern is below SpikeDiT's on visual cortex ($0.73$ and $0.73$, against $0.88$ and $0.86$), and on auditory cortex the pattern is lost at lags of $100$ to $200$\,ms ($0.04$ to $0.17$, against $0.65$ to $0.88$). The other autoencoder bin width, five times more training, or other learning rates did not close the gap: the best model per session, chosen post hoc among all variants, reaches a rate $r$ of $0.35$, $0.27$, $0.67$ and $0.53$. On auditory cortex, a multi-session model trained with the same recipe as the single-session generators performs like the reported one (rate $r$ of $0.79$ on both sessions).

Our adaptation further differs from LDNS in using a rectified flow instead of a denoising diffusion model, and a transformer that mixes time only through temporal convolutions instead of across the whole window. With one seed per model, the four sessions are case studies rather than a sample.

\begin{table}[h!]
\caption{LDNS-style single-session model (1-sess.) and SpikeDiT on four sessions. Rate and PSTH $r$: median over units of the correlation between the mean of the draws and the repeat mean, across stimuli (rate) or across stimuli and $20$\,ms bins (PSTH). Count: predicted / recorded spike count. Fano: predicted (recorded). Pattern and magnitude: Eq.~\eqref{eq:metrics-pattern}, with recording $=1$ for magnitude.}
\label{tab:ldns_style}
\centering
\small
\setlength{\tabcolsep}{4pt}
\begin{adjustbox}{max width=\textwidth}
\begin{tabular}{llcccccc}
\toprule
Session & Model & Rate $r$ & PSTH $r$ & Count & Fano (rec.) & Pattern $r$ & Magnitude \\
\midrule
Visual, RA\_211013 & 1-sess. & $0.354$ & $0.311$ & $0.752$ & $1.656$ ($1.097$) & $0.571$ & $0.567$ \\
 & SpikeDiT & $0.588$ & $0.530$ & $0.986$ & $1.206$ & $0.838$ & $0.710$ \\
Visual, RA\_211015 & 1-sess. & $0.238$ & $0.278$ & $0.712$ & $1.719$ ($1.100$) & $0.460$ & $0.536$ \\
 & SpikeDiT & $0.595$ & $0.522$ & $0.988$ & $1.210$ & $0.823$ & $0.703$ \\
\midrule
Auditory, PRN017a & 1-sess. & $0.671$ & $0.505$ & $0.801$ & $2.583$ ($1.529$) & $0.315$ & $0.093$ \\
 & SpikeDiT & $0.805$ & $0.691$ & $1.088$ & $1.688$ & $0.789$ & $0.437$ \\
Auditory, CLT036c & 1-sess. & $0.467$ & $0.285$ & $0.547$ & $2.515$ ($2.488$) & $0.360$ & $0.226$ \\
 & SpikeDiT & $0.797$ & $0.624$ & $1.026$ & $3.036$ & $0.724$ & $0.827$ \\
\bottomrule
\end{tabular}
\end{adjustbox}
\end{table}

% The all-model table is now in the main Results.

%%%%%%%%%%%%%%%%%%%%%%%%%%%%%%%%%%%

\clearpage
\FloatBarrier

\section{Learning-rate and bin-width selection}
\label{app:lr_sweep}

\paragraph{Learning rate.}
For every model we ran a small grid search over the peak learning rate around our initial $5\times10^{-4}$, up to $2\times10^{-3}$, with all other settings unchanged (Table~\ref{tab:lr_sweep}). For each model and dataset we select the learning rate with the highest session-mean noise-corrected $R^2$ and report all of that model's metrics at it. This selects $2\times10^{-3}$ for every model in the table on the visual dataset, where they share the pretrained stimulus encoder and readout; on the auditory dataset it selects $10^{-3}$ for SpikeDiT and Temporal FlowFA and $2\times10^{-3}$ for the Poisson encoder and the Schmidt model. We first extended the grid above $2\times10^{-3}$ for the Poisson encoder; since its accuracy declined there on both datasets (visual 0.549 and 0.524, auditory 0.491 and 0.459), we did not extend it for SpikeDiT, the Schmidt model or Temporal FlowFA. The LDNS-style models (Appendix~\ref{app:ldns_style}) are selected in the same way on their two sessions per dataset ($4\times10^{-3}$ visual, $5\times10^{-4}$ auditory). On the auditory dataset the learning rate matters little (SpikeDiT: 0.472 to 0.480). At the selected learning rates, SpikeDiT has the highest $R^2$ on the visual dataset (0.638; Poisson encoder 0.603), and on the auditory dataset it is close to the Poisson encoder's (0.480 against 0.496).

\begin{table}[h!]
\caption{Learning-rate grid search. Noise-corrected $R^2$ of the conditional mean (session means; 37 visual and 11 auditory cortex sessions) at each peak learning rate. Bold: the learning rate used for each model. ---: not available.}
\label{tab:lr_sweep}
\centering
\small
\setlength{\tabcolsep}{3pt}
\begin{adjustbox}{max width=\textwidth}
\begin{tabular}{lcccccccccccc}
\toprule
& \multicolumn{6}{c}{Visual cortex} & \multicolumn{6}{c}{Auditory cortex} \\
\cmidrule(lr){2-7}\cmidrule(lr){8-13}
& $2.5\times10^{-4}$ & $5\times10^{-4}$ & $10^{-3}$ & $2\times10^{-3}$ & $4\times10^{-3}$ & $8\times10^{-3}$ & $2.5\times10^{-4}$ & $5\times10^{-4}$ & $10^{-3}$ & $2\times10^{-3}$ & $4\times10^{-3}$ & $8\times10^{-3}$ \\
\midrule
SpikeDiT & 0.212 & 0.481 & 0.631 & \textbf{0.638} & --- & --- & --- & 0.473 & \textbf{0.480} & 0.472 & --- & --- \\
Poisson encoder & 0.138 & 0.369 & 0.563 & \textbf{0.603} & 0.549 & 0.524 & 0.452 & 0.466 & 0.484 & \textbf{0.496} & 0.491 & 0.459 \\
Schmidt model & 0.183 & 0.416 & 0.576 & \textbf{0.591} & --- & --- & 0.450 & 0.467 & 0.479 & \textbf{0.490} & --- & --- \\
Temporal FlowFA & 0.090 & 0.280 & 0.541 & \textbf{0.559} & --- & --- & 0.426 & 0.451 & \textbf{0.465} & 0.461 & --- & --- \\
Latent Gaussian & --- & 0.307 & 0.397 & \textbf{0.434} & --- & --- & --- & --- & --- & --- & --- & --- \\
\bottomrule
\end{tabular}
\end{adjustbox}
\end{table}

\paragraph{Bin width.}
We use 20\,ms output bins for the count baselines because we wanted baselines that capture shared variability: 20\,ms is the finest bin width at which both latent-variable baselines reach their best noise-correlation pattern agreement, with their Fano factors closest to the recording's. We also trained each baseline with 10, 5 and 1\,ms bins, at the learning rate selected at 20\,ms, and evaluated all of them on the common 20\,ms grid (Table~\ref{tab:bin_width}). At finer bins the Schmidt model's shared latent collapses towards the Poisson encoder: at 1\,ms its pattern agreement is 0.006 on visual and 0.003 on auditory cortex, and its covariance magnitude (0.008 and 0.005) equals the Poisson encoder's. Temporal FlowFA's variance diverges: on visual cortex its Fano factor is 26.6 at 10\,ms and above 100 at 5 and 1\,ms, and its magnitude nears 1 at 10\,ms (0.990) only because of that divergence. Its mean prediction collapses on auditory cortex at 5 and 1\,ms ($R^2$ 0.012 and 0.011) and on visual cortex at 1\,ms (0.062). SpikeDiT, in contrast, generates at 1\,ms with stable variability (visual cortex: Fano factor 1.27 against 1.22 recorded, pattern agreement 0.890; auditory cortex: 2.37 against 1.91, and 0.729). At no bin width does a baseline reach SpikeDiT's $R^2$ on visual cortex or its pattern agreement on either dataset.

\begin{table}[h!]
\caption{Count baselines trained at output bin widths from 20 to 1\,ms, each at the learning rate selected at 20\,ms, with SpikeDiT for reference. Session means on the common 20\,ms grid: noise-corrected $R^2$ (37 visual and 11 auditory cortex sessions), noise-correlation pattern agreement, covariance magnitude (recording $=1$) and Fano factor (recording: 1.22 on visual and 1.91 on auditory cortex); the last three use 23 visual cortex sessions. For each baseline, bold marks the best and italics the second-best bin width per column: highest $R^2$ and pattern $r$, magnitude closest to 1 by $|\ln\rho|$, and Fano factor closest to the recording's. The Poisson encoder has no shared variability by construction, so only its $R^2$ is marked.}
\label{tab:bin_width}
\centering
\small
\setlength{\tabcolsep}{3pt}
\begin{adjustbox}{max width=\textwidth}
\begin{tabular}{llcccccccc}
\toprule
& & \multicolumn{4}{c}{Visual cortex} & \multicolumn{4}{c}{Auditory cortex} \\
\cmidrule(lr){3-6}\cmidrule(lr){7-10}
& Bin & $R^2$ & Pattern $r$ & Magnitude & Fano & $R^2$ & Pattern $r$ & Magnitude & Fano \\
\midrule
Poisson encoder & 20\,ms & \emph{0.603} & $-0.002$ & 0.008 & 1.000 & \textbf{0.496} & $-0.017$ & 0.005 & 1.000 \\
 & 10\,ms & \textbf{0.607} & 0.002 & 0.008 & 1.000 & \emph{0.490} & 0.006 & 0.005 & 1.000 \\
 & 5\,ms & 0.598 & $-0.001$ & 0.008 & 1.000 & 0.490 & $-0.011$ & 0.005 & 1.000 \\
 & 1\,ms & 0.511 & 0.004 & 0.008 & 1.000 & 0.475 & 0.003 & 0.005 & 1.000 \\
\midrule
Schmidt model & 20\,ms & 0.591 & \textbf{0.546} & \textbf{0.144} & \textbf{1.021} & \emph{0.490} & \textbf{0.177} & \textbf{0.032} & \textbf{1.010} \\
 & 10\,ms & \emph{0.603} & \emph{0.405} & \emph{0.040} & \emph{1.007} & \textbf{0.492} & \emph{0.118} & \emph{0.012} & \emph{1.003} \\
 & 5\,ms & \textbf{0.615} & 0.193 & 0.011 & 1.001 & 0.485 & 0.047 & 0.006 & 1.000 \\
 & 1\,ms & 0.503 & 0.006 & 0.008 & 1.000 & 0.476 & 0.003 & 0.005 & 1.000 \\
\midrule
Temporal FlowFA & 20\,ms & \textbf{0.559} & \textbf{0.662} & \emph{0.549} & \textbf{1.459} & \textbf{0.465} & \textbf{0.454} & \textbf{1.547} & \textbf{3.702} \\
 & 10\,ms & \emph{0.535} & \emph{0.617} & \textbf{0.990} & \emph{26.556} & \emph{0.439} & \emph{0.311} & \emph{13.513} & 34.323 \\
 & 5\,ms & 0.486 & 0.560 & 3.478 & $>$100 & 0.012 & 0.223 & $>$100 & $>$100 \\
 & 1\,ms & 0.062 & 0.354 & $>$100 & $>$100 & 0.011 & 0.255 & $>$100 & \emph{24.465} \\
\midrule
SpikeDiT & 1\,ms & 0.638 & 0.890 & 0.736 & 1.271 & 0.480 & 0.729 & 0.861 & 2.374 \\
\bottomrule
\end{tabular}
\end{adjustbox}
\end{table}

\clearpage
\FloatBarrier

\section{Supplementary figures}
\label{sec:appendix-supp-figures}

%%%%%%%%%%%%%%%%%%%%%%%%%%%%%%%%%

\begin{figure}[t]
\includegraphics[width=0.99\linewidth]{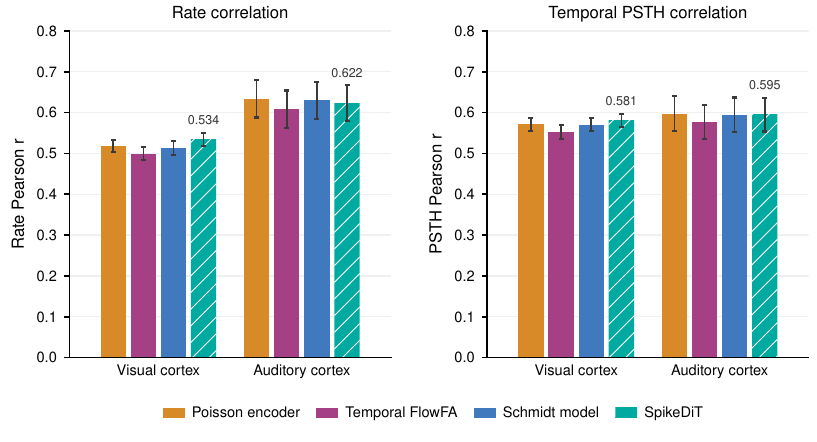}
\caption{\textbf{Conditional mean predictivity}
Conditional-mean prediction across visual and auditory recordings measured as firing rate correlation (left) and temporal PSTH correlation (right).
}
\label{fig:app-conditional-mean}
\end{figure}
\clearpage

%%%%%%%%%%%%%%%%%%%%%%%%%%%%%%%%%

\begin{figure}[t]
\includegraphics[width=0.99\linewidth]{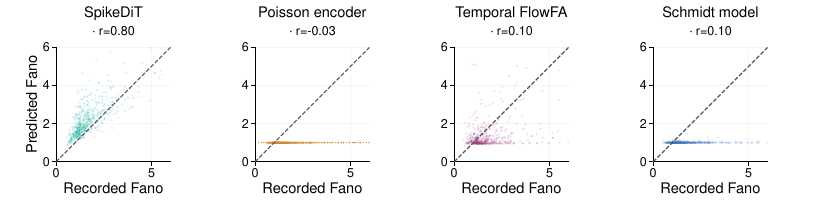}
\caption{\textbf{Fano factor correlations on auditory cortex dataset}
Predicted against recorded Fano factor per neuron for all auditory cortex sessions. Dashed
lines show identity.
}
\label{fig:app-fano-factor}
\end{figure}
\clearpage

\subsection{Noise correlation matrices}
%%%%%%%%%%%%%%%%%%%%%%%%%%%%%%%%%

%%%%%%%%%%%%%%%%%%%%%%%%%%%%%%%%%

%%%%%%%%%%%%%%%%%%%%%%%%%%%%%%%%%

\begin{figure}[h]
\includegraphics[width=0.99\linewidth]{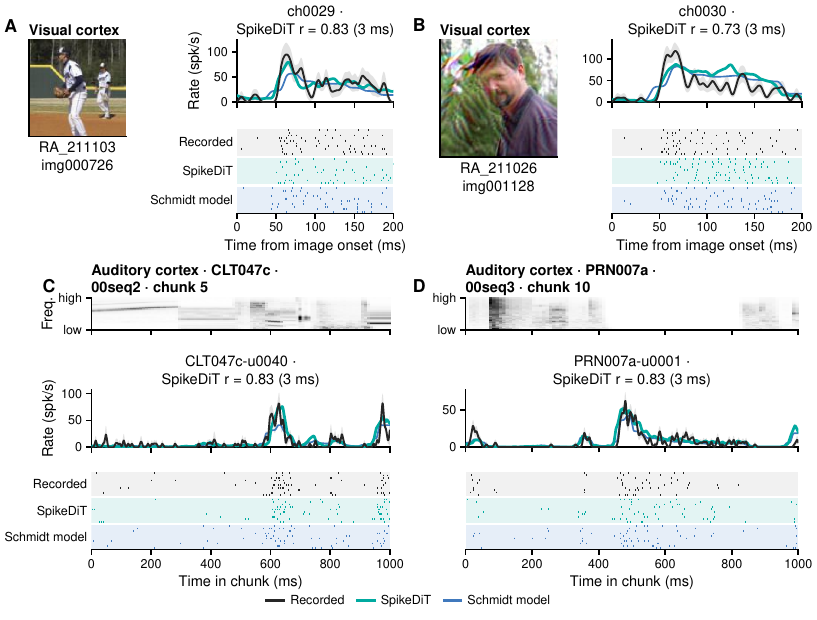}
\caption{\textbf{Example responses at fine timescales.}
Four units, each responding to one stimulus: two in visual cortex (A, B; the
image shown) and two in auditory cortex (C, D; with the cochleagram of the 1 s
chunk). Top: PSTHs of the recording (black, $\pm 1$ SEM over repeats), SpikeDiT
(teal) and the Schmidt model (blue), all smoothed with the same Gaussian
($\sigma$ = 3 ms) from 1 ms rates. SpikeDiT emits spikes on a 1\,ms grid. The Schmidt model emits
20 ms counts, which were placed uniformly at random inside their 20\,ms bin. Model PSTHs average all
presentations of the stimulus × K = 32 sample draws.
}
\label{fig:app-traces-examples}
\end{figure}

% %%%%%%%%%%%%%%%%%%%%%%%%%%%%%%%%%

% \begin{figure}
% \includegraphics[width=0.99\linewidth]{figures/appendix/...}

% \caption{

% }
% \label{fig:app-noise_matrices-1}
% \end{figure}

% %%%%%%%%%%%%%%%%%%%%%%%%%%%%%%%%%

% \begin{figure}
% \includegraphics[width=0.99\linewidth]{figures/appendix/...}

% \caption{

% }
% \label{fig:app-noise_matrices-1}
% \end{figure}

% \clearpage
% \section{Anonymized concurrent submission}
% \label{app:anon-tokenizers}
% We include the anonymized manuscript cited as \citet{anonymous2026tokenizers} for reference. It is not a contribution of this submission.

% \includepdf[pages=-, scale=0.85, frame,
%             pagecommand={\thispagestyle{fancy}}]{anon/anon_tokenizers_clean.pdf}

\end{document}